%% file: new_RBMV.tex
\documentclass[a4paper, 11pt]{article}
\usepackage[utf8]{inputenc}
\usepackage[english]{babel}
\usepackage[T1]{fontenc}
\usepackage{amsmath,amsfonts,amssymb,amsthm}
\usepackage{natbib}
\usepackage{graphicx}
\graphicspath{{figures/}}
\usepackage[font=footnotesize,labelfont=bf]{caption}
\usepackage{subcaption}
\usepackage{forloop}
\usepackage{appendix}

\usepackage[dvipsnames]{xcolor}
\definecolor{KelloggPurple}{RGB}{78, 42, 132}
\usepackage{hyperref}
\hypersetup{linkcolor=KelloggPurple, citecolor=KelloggPurple, colorlinks=true, urlcolor=KelloggPurple}
\usepackage[margin=2cm]{geometry}
\usepackage{mathpazo}
\usepackage{booktabs}

\usepackage{algpseudocode,algorithm}
\usepackage{tikz}

\newcommand{\RC}{{\mathcal{RC}}}

\newcommand{\p}{{\boldsymbol{p}}}
\newcommand{\vv}{{\boldsymbol{v}}}
\newcommand{\w}{{\boldsymbol{w}}}

\newcommand{\bb}{{\boldsymbol{b}}}
\newcommand{\vstar}{v^*}
\newcommand{\vvstar}{\boldsymbol{v}^*}

\newtheorem{theorem}{Theorem}
\theoremstyle{plain}
\newtheorem{definition}{Definition}

\newtheorem{lemma}{Lemma}
\newtheorem{prop}[theorem]{Proposition}

\title{Risk-Budgeted Mean-Variance Portfolios\thanks{We thank Luis Alvarez, Fernando Chague, Marcelo Fernandes, Bruno Giovannetti, Eduardo Mendes, and Marcelo Moreira for helpful comments and suggestions. We also thank seminar and conference participants at FGV EESP, the 2025 SBE Meeting, the 2026 Barcelona Workshop in Financial Econometrics, the University of São Paulo, and the University of Illinois at Urbana-Champaign. All errors are our own.}}
\usepackage{authblk}
\author[1]{\href{https://bfpc.github.io}{Bernardo Freitas Paulo da Costa}}
\affil[1]{\emph{School of Applied Mathematics, Getulio Vargas Foundation (FGV EMAp)}}
\author[2]{\href{https://rgriva.github.io}{Raul Riva}}
\affil[2]{\emph{Brazilian School of Economics and Finance, Getulio Vargas Foundation (FGV EPGE)}}
\author[1]{\href{https://github.com/rtargino/website}{Rodrigo Targino}}

\date{This version: \today}

\begin{document}
	\maketitle

	\begin{abstract}
    Mean-variance portfolios exploit expected returns but concentrate risk, while risk budgeting controls how risk is shared but ignores expected returns. We propose the Risk-Budgeted Mean-Variance (RBMV) portfolio, which adds a minimum expected return and a maximum volatility to the risk budgeting problem. The resulting program is convex, has a unique solution when feasible, and nests risk budgeting. The portfolio's distance to the risk budget traces a cost curve showing how much risk budgeting is given up for each extra unit of expected return. Out of sample, in U.S. stocks, industry portfolios, and multi-asset ETFs, RBMV earns higher average returns than risk parity, with much lower turnover and concentration than mean-variance portfolios.
    \end{abstract}
	\textbf{Keywords} Portfolio Allocation, Risk Parity, Risk Budgeting, Mean-Variance, Volatility;\\
	\textbf{JEL Classification} G1, G11;

	\clearpage

\input{sections/introduction.tex}

\input{sections/literature_review.tex}

\input{sections/mv_and_rb.tex}

\input{sections/methodology.tex}

\input{sections/empirical.tex}

\input{sections/conclusion.tex}

\clearpage

\bibliographystyle{apalike}
\bibliography{references.bib}

\clearpage
\appendix
\counterwithin{equation}{section}
\counterwithin{table}{section}
\counterwithin{figure}{section}

\input{sections/appendix.tex}

\end{document}

%% file: sections/introduction.tex
\section{Introduction} \label{sec:introduction}

The mean-variance framework of \cite{markowitz1952portfolio} remains the cornerstone of portfolio choice, but its practical performance is often disappointing. Because expected returns and covariances must be estimated, the optimal weights are very sensitive to small changes in the inputs, especially in expected returns \citep{best1991sensitivity, chopra1993effect}. The resulting portfolios tend to take extreme positions, concentrating capital and risk in a few assets \citep{green1992will}, and they often fail to beat the equally weighted portfolio out of sample \citep{demiguel2009optimal}.

\textit{Risk budgeting}, an alternative approach to portfolio construction, takes the opposite route. It ignores expected returns and chooses the portfolio weights so that each asset contributes a prespecified share of total risk, with \textit{risk parity} as the special case of equal risk shares. Risk parity became a popular investment model after the 2008 financial crisis \citep{roncalli2015introducing}, and its construction makes it more robust to estimation error than mean-variance optimization. Its weakness mirrors that of mean-variance portfolios: because it ignores expected returns, it typically delivers lower returns.

An investor who finds risk parity too conservative but mean-variance portfolios too concentrated faces an uncomfortable choice. A common practical answer is leverage: \cite{asness2012leverage} argue that turning the high risk-adjusted returns of risk parity into competitive returns requires leveraging the portfolio. A second answer is to mix the two portfolios, but a convex combination of weights gives no control over how risk is distributed along the way. A third answer modifies the risk budgeting problem, either by budgeting a risk measure that mixes expected return and volatility \citep{roncalli2015introducing} or by penalizing risk concentration jointly with a return objective \citep{feng2015scrip}. In these formulations, the trade-off is governed by parameters without a direct economic meaning, and some of the resulting optimization programs are not convex. Still, these approaches do not directly answer a simple question that such an investor faces: \textit{how large a deviation from a prespecified risk budget should I accept to reach a given minimum expected return?}

This paper proposes the Risk-Budgeted Mean-Variance (RBMV) portfolio, which answers this question with a single convex program and performs well out of sample across several settings and performance measures. We start from the logarithmic risk budgeting formulation of \cite{Maillard2010JPM}, which minimizes volatility subject to a constraint on the budget-weighted sum of log exposures, and add two constraints with a direct economic meaning: a minimum expected return and a maximum volatility. The resulting program is convex, its solution is unique whenever it is feasible, and it reduces to the risk budgeting portfolio when the moment constraints are slack. When they bind, the portfolio departs from the risk budget, but only as much as needed to meet the investor's requirements. RBMV can therefore be read in two ways: as a mean-variance problem regularized toward a desired distribution of risk, or as a risk budgeting portfolio tilted toward higher expected returns.

The RBMV formulation also makes the trade-off between higher expected returns and precise risk budgeting measurable. For each return requirement, we compute the distance between the portfolio's risk shares and the desired budget. Tracing this distance as the return floor rises yields a cost curve that tells the investor, before forming the portfolio, how much proximity to the risk budget each additional unit of expected return costs. In a calibrated example, the RBMV portfolios meet every interior return target with risk shares closer to the budget than a linear interpolation between the risk parity and mean-variance weights. The same calibration, together with a simulation exercise, illustrates the two problems that motivate the paper: mean-variance portfolios concentrate risk in a few assets and are fragile under estimation error, while risk parity is more stable but earns lower expected returns.

We then take RBMV to the data in three settings that stress it in different ways. The first uses the 50 largest stocks in the S\&P 500 index from 1946 to 2023, a demanding setting with many parameters to estimate and assets that share the same market risk. The second uses the ten Fama-French industry portfolios and the U.S. market portfolio from 1946 to 2026, favorable ground for mean-variance optimization because each asset is itself a diversified portfolio. The third uses six exchange-traded funds covering U.S. equities, Treasury bonds, gold, and commodities from 2008 to 2026, chosen following the building blocks of risk parity described by \cite{Qian2016Book}. In each setting, we rebalance monthly using only past data and compare three RBMV portfolios, whose return floors lie 80\%, 50\%, and 30\% of the way from the estimated expected return of risk parity to that of the mean-variance portfolio, with the Mean-Variance, Risk Parity, and equally weighted ($1/n$) portfolios.

The results are consistent across settings. In all three, every RBMV portfolio earns a higher average return than Risk Parity, while trading much less, holding much less concentrated portfolios, and suffering smaller maximum drawdowns than Mean-Variance (MV hereafter). With S\&P 500 stocks, the RBMV portfolio with the highest return floor nearly matches the Sharpe ratio of MV (0.37 against 0.38) with 28\% less turnover. With ETFs, on the home turf of risk parity, the RBMV portfolio with the lowest return floor earns 1.16 percentage points more per year than Risk Parity and has a higher Sharpe ratio (0.65 against 0.59). The return advantage over Risk Parity also survives transaction costs: in these two settings, Risk Parity would catch up only if trading costs exceeded 73 basis points per dollar traded, above the one-way cost of trading U.S. stocks that \cite{jones2002century} estimates for the 1990s -- arguably an upper bound on current trading costs. Ex ante, the distance of the RBMV portfolios to the risk budget increases with the return requirement at every formation date, as the cost curve suggests, and the results are robust to shrinkage estimators of the covariance matrix. The gains are smallest with industry portfolios, where mean-variance optimization plays at home and Risk Parity has the highest Sharpe ratio.

Our paper contributes to a literature that brings expected returns into risk budgeting \citep{roncalli2015introducing, feng2015scrip, haugh2017generalized, ardia2018beyond, costa2020generalized}. Relative to these approaches, RBMV is a convex program whose solution is unique when it exists, and its inputs are a minimum expected return and a maximum volatility rather than penalty weights or modified risk measures. It also reverses the usual logic. Rather than fixing how far the portfolio may move away from a risk-based allocation and searching for performance within that limit, as in \cite{ardia2018beyond} and \cite{costa2020generalized}, the investor fixes the return and volatility requirements, and the departure from the risk budget is the outcome. Finally, RBMV raises returns relative to risk parity without leverage, keeping the portfolio long-only and fully invested.

The remainder of the paper is organized as follows. Section~\ref{sec:lit_review} reviews the related literature. Section~\ref{sec:mv_and_rb} reviews the mean-variance and risk budgeting problems and illustrates their trade-offs in a calibrated example, with and without estimation error. Section~\ref{sec:our_methodology} introduces the RBMV portfolio, discusses its properties, and compares it with a linear interpolation between the risk parity and mean-variance portfolios. Section~\ref{sec:empirical_application} presents the empirical applications, including transaction costs, the distance to the risk budget, and robustness checks with shrinkage estimators. Section~\ref{sec:conclusion} concludes. Appendix~\ref{app:proofs} collects the proofs, and Appendices~\ref{app:tables} and~\ref{app:figures} report the robustness results.

%% file: sections/literature_review.tex
\section{Literature Review}
\label{sec:lit_review}

Our work relates to three strands of literature: extensions of mean-variance optimization that address estimation error and concentration, risk parity and risk budgeting, and a smaller literature that brings expected returns into risk budgeting.

\paragraph*{Mean-Variance Portfolios and Estimation Error.} A large literature tries to fix the fragility of mean-variance portfolios described in the introduction. The proposed remedies improve the inputs through shrinkage, Bayesian priors, or resampling \citep{jorion1986bayes, Black1991, michaud1989markowitz, ledoit2003improved, ledoit2004well, ledoit2020analytical}, constrain the weights \citep{jagannathan2003risk, demiguel2009generalized}, or combine the mean-variance portfolio with simpler ones \citep{kan2007optimal, tu2011markowitz}. These approaches act on the moment estimates or on the weights, and give the investor no direct control over how risk is shared among assets. RBMV regularizes the mean-variance problem through the risk budget instead. It is complementary to better moment estimates, which we use in our robustness checks, and, unlike combinations of portfolios, it optimizes over all portfolios that meet the investor's requirements.

\paragraph*{Risk Parity and Risk Budgeting.} Risk parity, a term coined by \cite{Qian2005RiskParity}, allocates capital so that each asset contributes equally to total portfolio risk \citep{Qian2016Book}. \cite{Maillard2010JPM} formalized the equal risk contribution portfolio and introduced the logarithmic formulation on which our methodology builds, and \cite{Roncalli2013Book} generalized it to arbitrary risk budgets. Existence and uniqueness of risk budgeting portfolios are studied by \cite{daCosta2023risk} and \cite{cetingoz2024risk}. Risk parity belongs to a broader family of risk-based portfolios that do not use expected returns, which also includes the minimum-variance and maximum diversification portfolios \citep{choueifaty2008toward}. \cite{clarke2013risk} show analytically that systematic risk drives many assets out of long-only minimum-variance and maximum diversification portfolios, whereas risk parity holds every asset, and \cite{chaves2011risk} compare risk parity with other heuristic allocations. The framework has been extended to other risk measures, including expected shortfall, downside risk, and expectiles \citep{bruder2016risk, jurczenko2019expected, ji2018risk, bellini2021risk, mausser2018long}, to cardinality constraints \citep{anis2022cardinality}, to budgets on risk factors rather than assets \citep{Meucci2015Risk, Roncalli2016QF, Lassance2022OR, cetingoz2025asset}, and to dynamic settings \citep{pesenti2024risk}. A parallel literature develops efficient algorithms to compute these portfolios \citep{griveau2013fast, chaves2012efficient, spinu2013algorithm, bai2016least}, including stochastic optimization methods for risk measures without closed-form risk contributions \citep{daCosta2023risk}.

By design, risk budgeting ignores expected returns. Its main drawback is therefore low returns, not bad risk control. \cite{asness2012leverage} argue that risk parity earns high risk-adjusted returns because it overweights safer assets, which leverage-averse investors underprice, and that turning these risk-adjusted returns into competitive returns requires leverage. Consistent with this view, the simple risk parity benchmark of \citet[Section~5.3.6]{Qian2016Book} holds portfolio weights that add up to 200\%. \cite{anderson2012will} show that the historical outperformance of risk parity is sensitive to the start and end dates of the backtest and to transaction costs, especially for levered versions. RBMV instead raises returns \textit{without} leverage.

\paragraph*{Expected Returns in Risk Budgeting.} A more recent literature brings expected returns into risk budgeting, and it is the one closest to our work. \cite{roncalli2015introducing} applies risk budgeting to a generalized risk measure equal to a multiple of the portfolio volatility minus the portfolio expected return, where the multiple sets the trade-off between the two. The budget then applies to contributions to this combined measure. In RBMV, the budget keeps its meaning as a target for each asset's share of volatility, and the return requirement enters as an explicit constraint. \cite{feng2015scrip} nest many risk parity formulations in a general problem that minimizes a measure of risk concentration plus a weighted convex term, such as the negative expected return or a mean-variance objective. Their problem is nonconvex in general, and the weight on the second term has no direct economic interpretation.

Other papers move risk-based portfolios toward better performance. \cite{haugh2017generalized} budget risk across possibly overlapping groups of assets, a problem that is nonconvex in general. \cite{ardia2018beyond} adjust risk-based portfolios to better align each asset's contribution to performance with its contribution to risk, while bounding how far the weights may move. \cite{costa2020generalized} maximize expected return net of risk while bounding the dispersion of risk contributions. In both cases, the investor fixes how far the portfolio may move away from the risk-based allocation and the optimizer looks for performance within that limit. RBMV reverses this logic: the investor fixes the return and volatility requirements, which is natural in the asset allocation context, and the departure from the designated risk budget is the outcome. Finally, \cite{li2022multi} solve multi-period problems with either a mean-variance or a risk parity objective and compare the two out of sample. RBMV does not ask the investor to choose between these objectives: it combines a return requirement and a risk budget in a single problem, and the return floor lets the investor select any intermediate point between the two.

%% file: sections/mv_and_rb.tex
\section{Mean-Variance and Risk Budgeting} \label{sec:mv_and_rb}
This section briefly reviews the mean-variance and risk budgeting portfolio problems. We start with basic notation. We use uppercase letters to indicate random variables, and bold symbols to denote a vector of variables with the same name, so that $\boldsymbol{x} = (x_1, x_2, \ldots, x_n)$, for example. The investor can allocate resources across $d \in \mathbb{N}$ assets with strictly positive current prices $\p\equiv (p_1,\ldots, p_d)$, and corresponding future (random) prices $\boldsymbol{P}\equiv (P_1, \ldots, P_d)$.

Even though portfolio allocation problems are generally described in terms of portfolio proportions, the risk budgeting problem is more easily described in terms of dollar amounts. That will also be true for our methodology since we connect the traditional mean-variance framework to the risk budgeting problem. Hence, we develop our setup assuming the investor has a total \textit{dollar} amount $v_0 > 0$ to invest across the risky assets. The investor's problem consists of picking a vector of dollar amounts $\vv = (v_1, v_2, \ldots, v_d)$ to invest, with $\sum_{i=1}^d v_i = v_0$. We further assume that $v_i \geq 0$, i.e., the investor will build a long-only portfolio. The logarithmic risk budgeting formulation used below, and consequently our methodology, requires strictly positive exposures.

After choosing the dollar amount $v_i$ to be allocated to asset $i$, this investor acquires $v_i/p_i$ shares of this asset, which will have a value of $v_i \cdot \frac{P_i}{p_i}$ in the future. We call $v_i$ the \emph{exposure} of the portfolio to the $i^\text{th}$ asset, and $w_i \equiv v_i/v_0 \ge 0$ its portfolio \emph{weight}, that is, the proportion of the budget invested in asset $i$, so that $\sum_{i=1}^d w_i = 1$.

For any exposure vector $\vv$, its dollar \emph{return}, measured relative to the amount invested, is the random variable
\begin{align}
    \label{eq:def-returen}
    R(\vv)
    \equiv \sum_{i = 1}^d v_i \left(\frac{P_i}{p_i}-1\right)\,.
\end{align}
For a fully invested portfolio, this equals $\sum_{i=1}^d v_i P_i/p_i - v_0 = v_0 R(\w)$, where $R(\w) \equiv \sum_{i=1}^d w_i(P_i/p_i-1)$ is the portfolio return rate. Defining $R(\vv)$ relative to the amount invested also lets us evaluate the unnormalized exposure vectors used in the risk budgeting problem.

We further assume that $\mu \in \mathbb{R}^d$ and $\Sigma \in \mathbb{R}^{d\times d}$ are the expected returns and the covariance matrix of the asset return rates $P_i/p_i-1$, respectively. We assume that $\Sigma$ is positive definite. Thus, $\mu(R(\vv)) \equiv \mathbb{E}[R(\vv)] = \mu^\top\vv$ and $\sigma(R(\vv)) = \sqrt{\vv^\top\Sigma\vv}$. In this population setup, the investor knows these moments; in the estimation-error exercise below and in the empirical application, they are estimated from observed returns. Throughout this section, Sharpe ratios use a zero risk-free rate.

\subsection{The Mean-Variance Portfolio Problem}
\label{sec:Markowitz}

The traditional long-only mean-variance problem balances expected return, $\mu(R(\w)) \equiv \mu^\top \w$, against portfolio variance, $\sigma^2(R(\w)) \equiv \w^\top \Sigma \w$.
One mathematical formulation for the portfolio selection problem is:
\begin{equation}
    \label{eqn:Markowitz-ret-target}
    \begin{array}[t]{rl}
        \min\limits_{\w \geq 0} & \sigma(R(\w)) \\[0.5ex]
        \text{s.t.} & \sum_{i=1}^d w_i = 1 \\[0.5ex]
        & \mu(R(\w)) \ge \mu_{\min}^{MV},
    \end{array}
\end{equation}
where $\mu_{\min}^{MV}$ is the minimum expected return accepted by the investor. The first constraint corresponds to the intuitive idea that the $w_i$'s are indeed portfolio weights, while the second is the \emph{target return} constraint. We could also have cast this problem as a return maximization program under a volatility constraint. The formulation above, however, will be more convenient when we introduce our methodology.

If, instead, the investor is interested in the portfolio exposures $\vv = v_0 \w$, substituting $\w := \vv/v_0$ in the Markowitz portfolio problem yields
\begin{equation}
    \begin{array}[t]{rl}
        \min\limits_{\vv \geq 0} & \frac{1}{v_0} \sigma(R(\vv)) \\[0.5ex]
        \text{s.t.} & \frac{1}{v_0}\sum_{i=1}^d v_i = 1 \\[0.5ex]
        & \frac{1}{v_0} \mu(R(\vv)) \ge \mu_{\min}^{MV}.
    \end{array}
\end{equation}

A positive constant multiplying the objective function will not change the optimal solution. Moreover, we can multiply both sides of the constraints by $v_0$ and have the equivalent optimization problem:
\begin{equation}
    \label{eqn:Markowitz-ret-exposures}
    \begin{array}[t]{rl}
        \min\limits_{\vv \geq 0} & \sigma(R(\vv)) \\[0.5ex]
        \text{s.t.} & \sum_{i=1}^d v_i = v_0 \\[0.5ex]
        & \mu(R(\vv)) \ge \mu_{\min}^{MV} \cdot v_0.
    \end{array}
\end{equation}

The first constraint implies that we have a \emph{fully invested} portfolio, so we interpret $v_0$ on its right-hand side as the total wealth of the investor.
Note that the expected return constraint, when formulated as a function of the exposures $\vv$, must also include a $v_0$ factor, since the left-hand side is homogeneous of degree one in $\vv$. Furthermore, if we rescale the total wealth by a factor $\gamma > 0$, the corresponding portfolio exposures will be scaled by $\gamma$ as well.

We denote by $\vvstar_{MV}$ the solution to problem~\eqref{eqn:Markowitz-ret-exposures}.
The return rate corresponding to this allocation is denoted $\mu_{MV} = \frac{1}{v_0}\cdot\mu(R(\vvstar_{MV}))$.
Usually, this is equal to the parameter $\mu_{\min}^{MV}$ in problem \eqref{eqn:Markowitz-ret-exposures} and will differ only when $\mu_{\min}^{MV}$ is chosen as something smaller than the return rate of the minimum variance portfolio.
Likewise, we define $\sigma_{MV} = \frac{1}{v_0}\cdot\sigma(R(\vvstar_{MV}))$.

\subsection{The Risk Budgeting Portfolio Problem}

One important drawback of the mean-variance approach is concentrating the portfolio on a few assets with high Sharpe ratios (the ratio between expected returns and volatility). This is an undesirable feature from the risk management perspective since it will make the portfolio's overall risk heavily dependent on what happens to a few assets. Another drawback is how sensitive the optimal portfolio is to small changes in $\mu$ and $\Sigma$ (see, for instance, \cite{Li2015JBES} for a modern review). Small changes in these parameters might induce sharp changes to optimal weights.

To circumvent the issue related to risk concentration, \cite{Maillard2010JPM} and \cite{Roncalli2013Book} introduced the heuristic idea of forcing the investor to define a budget for the maximum risk each individual asset can expose the overall portfolio to. This budget is a safeguard against overly concentrating overall risk. Before defining the risk budgeting portfolio problem, we define the risk contribution of individual assets.
\begin{definition}
	The \emph{risk contribution} of asset $i$ to the total portfolio risk $\sigma\left(R(\vv)\right)$, which we denote by $\RC_i(\vv)$, is given by:
	\begin{equation}
		\RC_i(\vv) \equiv v_i \cdot \frac{\partial \sigma(R(\vv))}{\partial v_i}
        = \frac{v_i(\Sigma\vv)_i}{\sqrt{\vv^\top\Sigma\vv}}\,, \qquad \vv \ne \boldsymbol{0}.
	\end{equation}
\end{definition}

Using this definition, we see that the risk contribution of a certain asset to the overall risk can be high for either of two reasons: 1) there is a large exposure to asset $i$, i.e., $v_i$ is high; 2) an increment in the exposure $v_i$ will cause a large increase in $\sigma(R(\vv))$, which depends on the whole correlation structure of asset returns.\footnote{Even though our discussion uses the standard deviation of (dollar) returns as the chosen risk measure, this definition can be applied to any coherent risk measure (in the sense of \cite{Artzner1999MF}) that is homogeneous of degree one and differentiable at the exposure vector $\vv$. Extending the methodology to these more general risk measures that are homogeneous of degree one is not hard. We chose to work with the standard deviation to create the connection with the mean-variance framework.}

Since $\sigma(R(\vv))$ is a homogeneous function of degree one when seen as a function of $\vv$, Euler's theorem for homogeneous functions implies that we can write:
\begin{equation}
\label{eq:sigma_equals_RC}
	\sigma(R(\vv)) = \sum_{i=1}^{d}\RC_i(\vv).
\end{equation}

In this sense, it is natural to interpret $\RC_i(\vv)$ as how much asset $i$ contributes to the portfolio's total risk. We also note that $\RC_i(\vv)$ is a homogeneous function of degree one. To define the risk budgeting problem, we assume that the investor chooses $d$ strictly positive proportions $b_i$ that represent each asset's target share of the overall portfolio risk. We call $\bb = (b_1, \dots, b_d)$ the \emph{risk budget} and assume $\sum_{i=1}^d b_i = 1$. We are now ready to define the risk budgeting portfolio.

\begin{definition}[The Risk Budgeting Portfolio]
For a risk budget $\bb = (b_1, \dots, b_d)$ and a total endowment $v_0$, the \emph{risk budgeting} (RB) portfolio is defined by a strictly positive vector of exposures $\vv$ that satisfies
\begin{equation}
	b_i\cdot \sigma(R(\vv)) = \RC_i(\vv)\,, \qquad \text{for all} \quad i=1, \ldots, d\;, \label{eq:RB_def}
\end{equation}
and ensures that $v_0 = \sum\limits_{i=1}^{d}v_i$.
\end{definition}

We highlight that if some $\vv$ satisfies \eqref{eq:RB_def}, any other vector $\gamma \cdot \vv$ with $\gamma > 0$ will also satisfy the same condition. It is the requirement of full investment that identifies the scale of the risk budgeting portfolio.

One example of a risk budgeting portfolio is the \emph{risk parity portfolio}, in which every asset has equal risk contribution, that is $\bb \equiv (\frac{1}{d}, \ldots, \frac{1}{d})$. In this case, even though assets are allowed to have different volatilities, each asset will contribute equally to the overall risk. As another example, assume $d = 3$ and the risk budget is $\bb = (0.5, 0.3, 0.2)$. This means that the investor targets a portfolio in which the assets have risk shares of 50\%, 30\%, and 20\%, respectively.

Now, we further characterize the risk budgeting portfolio. The next lemma, whose proof is given in Appendix~\ref{app:proofs}, is crucial for our methodology since it hints at how to compute $\vv$ in practice.

\begin{lemma}
\label{prop:RB-equivalent}
Given a budget $\bb$ and a total endowment $v_0$, the risk budgeting portfolio is the portfolio with strictly positive exposure $\vv$ that satisfies
\begin{align}
	\label{eq:RB-cross-condition}
	b_i \, \RC_j(\vv) & = b_j\, \RC_i(\vv)\,,
	\qquad \text{for all} \quad i, j =1, \ldots, d\,, \\
	\label{eq:RB-total-condition}
	v_0 & = \sum\limits_{i=1}^{d}v_i \,.
\end{align}
\end{lemma}

This lemma characterizes risk budgeting through a nonlinear system of equations. Although the volatility contributions above have a closed form, solving this system directly can be cumbersome for large $d$, and more involved differentiable risk measures may not have closed-form contributions. Following an insight from \cite{Maillard2010JPM}, we propose computing $\vv$, up to a scaling factor, as the solution of a convex optimization problem whose stationarity equations imply those in Lemma~\ref{prop:RB-equivalent}. This is introduced by the next proposition, whose proof is given in Appendix~\ref{app:proofs}.

\begin{prop}
\label{prop:RB-opim-old}
Given a risk budget $\bb$, any optimal solution $\vvstar$ to
\begin{align}
	\label{eqn:RB-optimisation1}
	\min_{\vv \in \mathbb{R}^d_{++}} \sigma(R(\vv))\, , \qquad \text{subject to} \quad & \sum_{i = 1}^d b_i \log(v_i) \ge 0
\end{align}
is proportional to the exposure $\vv$ of the RB portfolio for risk budget $\bb$.
\end{prop}

Proposition \ref{prop:RB-opim-old} provides a numerical characterization of $\vv$. It identifies the ray along $\vv^*$ that contains the desired risk budgeting exposure $\vv$. The risk budgeting portfolio is a rescaled version of $\vv^*$ such that the portfolio is fully invested. Formally, the risk budgeting portfolio is $\vv = \frac{v_0}{\sum_{i=1}^{d}v_i^*}\cdot \vv^*$.

From the optimization point of view, the volatility objective is convex, and the constraint is the upper-contour set of a strictly concave function, hence a convex feasible set. The objective is not strictly convex along rays because it is homogeneous of degree one. However, minimizing volatility is equivalent to minimizing its square, $\vv^\top\Sigma\vv$, which is strictly convex since $\Sigma$ is positive definite. Thus, the optimal solution $\vv^*$, if it exists, is unique, and the problem can be solved using convex optimization methods. Consequently, for a given budget $\bb$ and endowment $v_0$, the risk budgeting portfolio $\vv$, if it exists, is unique.\footnote{\cite{daCosta2023risk} shows that the logarithmic constraint is binding at the optimal solution.}

Similarly to the mean-variance optimization problem, we denote by $\vvstar_{RB}$ the solution to problem~\eqref{eqn:RB-optimisation1}.
The return rate and volatility corresponding to this allocation are denoted, respectively, by
$\mu_{RB} \equiv \frac{1}{\sum_{i=1}^d \vstar_{RB,i}}\mu(R(\vvstar_{RB}))$ and $\sigma_{RB} \equiv \frac{1}{\sum_{i=1}^d \vstar_{RB,i}}\sigma(R(\vvstar_{RB}))$.

\subsection{Comparing Both Approaches}
We now contrast both approaches. The mean-variance portfolio delivers the portfolio with the lowest overall risk among the portfolios with high enough expected returns. The price to pay for such optimality is typically the concentration of the portfolio on a few assets and high sensitivity to small changes in input parameters, which is especially important when $\mu$ and $\Sigma$ have to be estimated.

On the other hand, the risk budgeting framework allows the investor to have full control over the distribution of overall risk across different assets. The price to pay for such control is, in general, a portfolio with lower returns when compared with a mean-variance portfolio with the same volatility. To make this trade-off clear, we provide a numerical example with calibrated parameters. Then, we introduce moment estimation errors via a simulation exercise.

We assume $d=5$ and use the following population moments for the mean returns $\mu$, the individual standard deviations $s$ and correlation matrix $C$:
\begin{equation}\label{eq: calibration}
	\mu = \begin{bmatrix}
		0.05 \\
		0.12\\
		0.09\\
		0.05\\
		0.15
	\end{bmatrix}, \quad
	s=
	\begin{bmatrix}
		0.10\\
		0.20\\
		0.15\\
		0.08\\
		0.13
	\end{bmatrix}, \quad
	C = \begin{bmatrix}
		1 & 0.20 & 0.40 & 0.25 & 0.50\\
		0.20 & 1 & -0.20 & 0.40 & 0.6\\
		0.40 & -0.20 & 1 & -0.10 & 0.30\\
		0.25 & 0.40 & -0.10 & 1 & 0.30\\
		0.50 & 0.60 & 0.30 & 0.30 & 1
	\end{bmatrix}\,.
\end{equation}
We further define $\Sigma \equiv \operatorname{diag}(s)\,C\,\operatorname{diag}(s)$, so that $\Sigma_{ij} = s_i C_{ij} s_j$.

\subsubsection{No Estimation Error}
\begin{figure}[t]
  \centering
  \caption{Calibrated efficient frontier (black dashed line) and four long-only reference portfolios. Return and volatility axes are percentages. The equal-weight portfolio is labeled $1/n$.}
  \label{fig: frontier}
  \includegraphics[width=\textwidth]{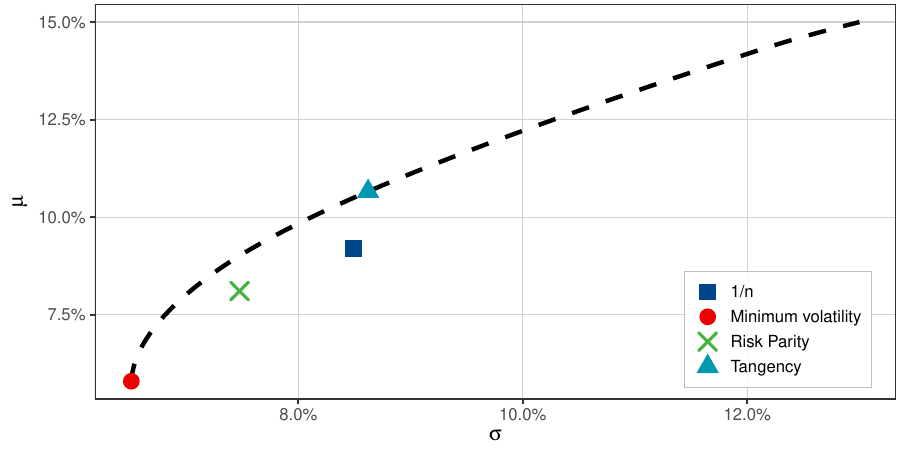}
\end{figure}

With these population moments at hand, we compute the Markowitz efficient frontier, defined as the points in the $(\sigma, \mu)$-plane that denote the volatility and expected returns of mean-variance portfolios. This is represented by the black dashed line in Figure~\ref{fig: frontier}. Given the moments above, no long-only portfolio can have a higher expected return at the same volatility than a portfolio on this frontier.

\begin{table}[htbp]
  \centering
  \footnotesize
  \caption{Calibrated population portfolio moments and concentration. Return and volatility are percentages; Sharpe ratios and Gini indices are dimensionless. The first asset mean is 5\%, matching the implemented calibration.}
  \label{tab: moments}
  \input{tables/tab_calibrated_portfolios.tex}
\end{table}

Figure~\ref{fig: frontier} also shows the location of four portfolios. The red circle represents the minimum-volatility portfolio, defined as the portfolio with the lowest possible volatility among fully invested long-only portfolios. The green diagonal cross represents the risk parity portfolio, which is the risk budgeting portfolio where all assets contribute equally to overall risk, i.e., $\bb = (0.2, 0.2, 0.2, 0.2, 0.2)$. The teal triangle locates the tangency portfolio, defined as the point along the frontier with the highest ratio of expected return to volatility (the Sharpe ratio). In this numerical exercise, it is selected from a grid of 300 frontier portfolios. Finally, the blue square represents the portfolio with equal weights on all assets, identified by $\w = (0.2, 0.2, 0.2, 0.2, 0.2)$ and labeled $1/n$ in the figure.

We highlight two important features in Figure~\ref{fig: frontier}. First, the risk parity portfolio is not identical to the equal-weight portfolio. In the risk budgeting framework, even if we require risk parity, weights are not necessarily equal across assets because the assets have different volatilities and their returns are not assumed to be independent. Second, in this example, the risk parity portfolio lies strictly below the efficient frontier. This means that there exist portfolios that dominate it in the mean-variance sense. However, these dominating portfolios do not satisfy the same equal-risk-contribution condition. The cost of risk budgeting here is the loss of mean-variance optimality. More generally, risk budgeting can move portfolios into the interior of the feasible mean-variance region.

Table~\ref{tab: moments} illustrates these points with portfolio summary statistics. By design, the tangency portfolio has the highest Sharpe ratio among the portfolios shown. The table also shows one of the important drawbacks of the mean-variance framework, which is the concentration of weights on a few assets. In the column labeled \emph{Weight Gini}, we report the Gini index of the portfolio weights.\footnote{Given a nonnegative vector $\boldsymbol{x} = (x_1, \ldots, x_n)$ with positive sum, we define its Gini index as $\frac{\sum_{i=1}^{n} \sum_{j=1}^{n} |x_i - x_j|}{2 n \sum_{i=1}^{n} x_i}$.} For a portfolio of $d$ assets, this unadjusted concentration measure ranges from zero to $(d-1)/d$. It is zero when all weights equal $1/d$, and reaches $(d-1)/d$ when the entire portfolio is invested in a single asset. For $d=5$, the maximum is therefore 0.8. Table~\ref{tab: moments} shows that the risk parity portfolio has a much lower weight Gini than the tangency portfolio. In this example, the risk parity portfolio gives up some Sharpe ratio in exchange for lower weight concentration; lying below the frontier alone does not guarantee lower concentration.

The last column in Table~\ref{tab: moments}, labeled \emph{Risk Gini}, reports the Gini index of the risk contributions $\RC_i(\vv)$. These are nonnegative for the reference portfolios in this example. Dividing all contributions by total volatility leaves their Gini index unchanged. Among the portfolios shown, the tangency portfolio has the highest concentration of risk by this measure, while the risk parity portfolio has the lowest by design. The last column also illustrates that a portfolio with evenly distributed weights will not, in general, have evenly distributed risk contributions.

\begin{figure}[t]
  \centering
  \caption{Calibrated concentration. The left panel shows portfolio-weight Gini along the efficient frontier (solid blue curve), the risk-parity reference (dashed green line), and the minimum-volatility (red circle) and tangency (teal triangle) portfolios. The right panel shows each asset's share of portfolio volatility; blue, red, green, teal, and purple identify Assets 1--5.}
  \label{fig: gini_frontier}
  \includegraphics[width=\textwidth]{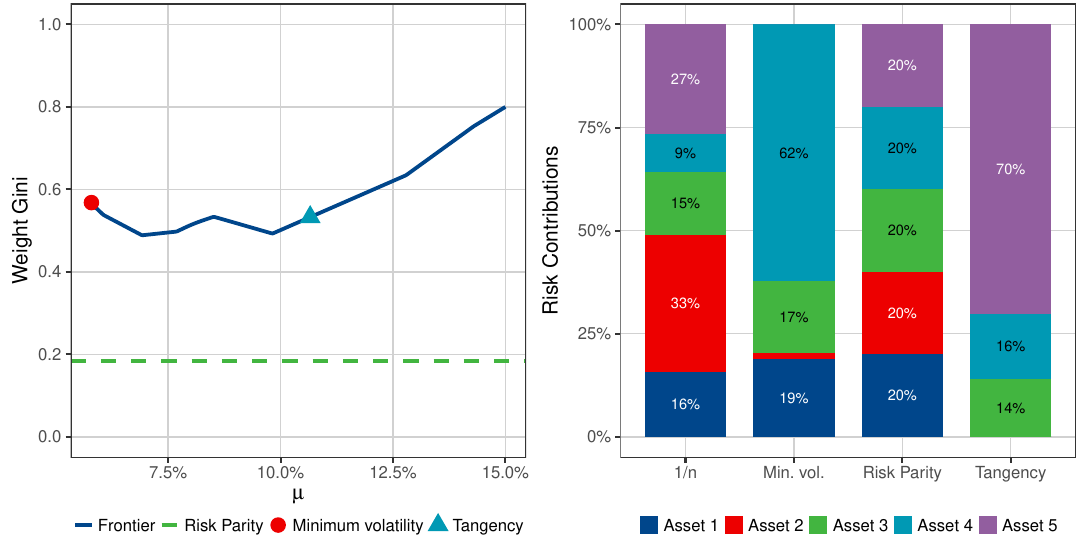}
\end{figure}

Figure~\ref{fig: gini_frontier} further documents this tendency of the mean-variance approach to concentrate risk. In the left panel, the solid blue curve shows the portfolio-weight Gini along the efficient frontier, while the dashed green line shows the risk parity portfolio's weight Gini. The red circle and teal triangle identify the minimum-volatility and tangency portfolios, respectively. Along the frontier, the concentration measure ranges from about 0.49 to 0.80, uniformly above the risk parity portfolio's weight Gini of about 0.18.\footnote{The Gini index is also a commonly used measure of wealth inequality. As a reference of absolute magnitudes, the Gini index for South Africa, ranked as the most unequal country in the World Bank's database, has a Gini index of 0.63. Brazil has a Gini index of 0.52, while the U.S. Gini index is around 0.41, and Sweden is around 0.29. See the data at \url{https://data.worldbank.org/indicator/SI.POV.GINI}.}

The right panel shows the normalized risk contributions $\RC_i(\vv)/\sigma(R(\vv))$, expressed as percentages of total portfolio volatility. Here the colors identify assets rather than portfolios: blue, red, green, teal, and purple correspond to Assets 1 through 5, respectively. As expected, the risk parity portfolio has $\RC_i(\vv)/\sigma(R(\vv)) = \frac{1}{5}$ across the five assets. On the other hand, the risk shares of the tangency portfolio are very different across assets. Asset 5 contributes roughly 70\% of the overall risk of that portfolio, indicating a strong level of risk concentration. Even the equally weighted portfolio displays some risk concentration: Asset 2 accounts for about one third of total volatility, while Asset 4 accounts for less than 10\%.

Mean-variance and risk budgeting are different allocation frameworks with different strengths and weaknesses. This first exercise without estimation error shows the tendency mean-variance portfolios have in concentrating weights and the overall risk in a few assets. Risk budgeting is an explicit safeguard against this issue. The cost of such a safeguarding mechanism is the lack of mean-variance optimality.

\subsubsection{Adding Estimation Error} \label{sec:adding_estimation_error}
Our discussion so far assumed that the portfolio manager knows $\mu$ and $\Sigma$. Now, we study the role of estimation error and how these two frameworks will behave in a more challenging scenario. We conduct the following procedure 500 times:
\begin{enumerate}
	\item We simulate 250 independent return vectors from $N(\mu, \Sigma)$;
	\item With these returns, we compute the sample average and the sample covariance matrix, denoted by $\widehat{\mu}$ and $\widehat{\Sigma}$, respectively;
	\item Given $\widehat{\mu}$ and $\widehat{\Sigma}$, we compute the risk parity weights $\w_{RP}$ and the return-maximizing mean-variance weights $\w_{10\%}$ subject to an estimated-volatility ceiling of 10\%;
	\item We compute these portfolios' true expected returns and volatility, which depend on $\mu$ and $\Sigma$, and not on estimated moments.
\end{enumerate}

\begin{figure}[htbp]
  \centering
  \caption{Estimation error in 500 trials of 250 Gaussian observations, with seed 1234. MV uses a 10\% estimated-volatility ceiling. The left panel evaluates the resulting MV (blue) and risk-parity (red) weights using population moments, with black crosses marking the theoretical portfolios. Population volatility need not satisfy the estimated ceiling. The right panel shows histograms of the corresponding weight Gini values using the same colors.}
  \label{fig: cloud_plot}
  \includegraphics[width=\textwidth]{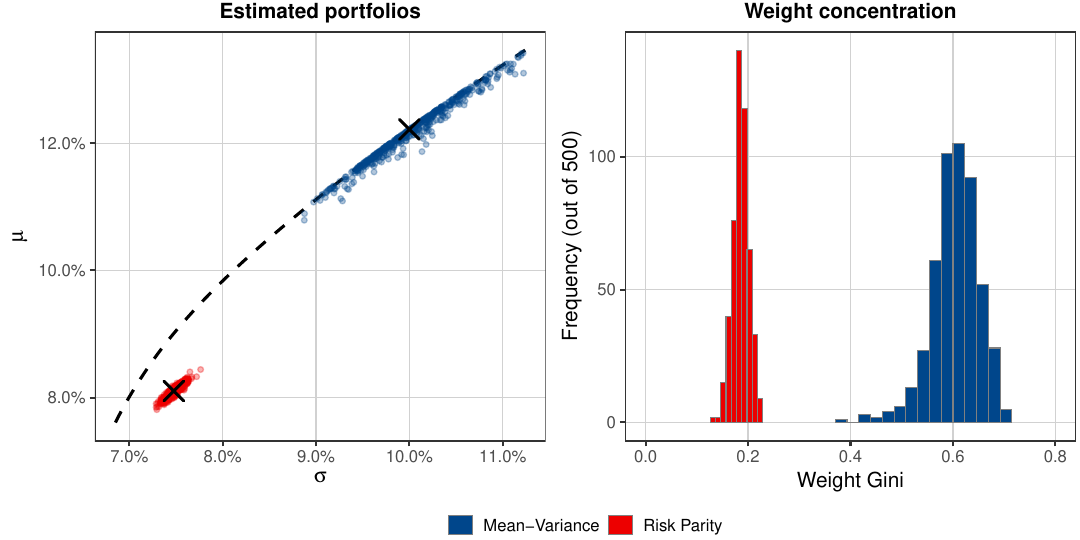}
\end{figure}

Each simulated sample generates two dots in the left panel of Figure~\ref{fig: cloud_plot}: a red dot for the estimated risk parity portfolio and a blue dot for the estimated mean-variance portfolio with a 10\% volatility ceiling. Each cloud therefore contains 500 dots, evaluated using population moments. The black dashed frontier is also constructed from population moments. Black diagonal crosses mark the population risk parity portfolio and the population mean-variance portfolio with 10\% volatility. The 10\% constraint is imposed using $\widehat{\Sigma}$, so an estimated portfolio's population volatility may be above or below 10\%.

The most striking fact from these simulations is that the cloud around the risk parity portfolio is much more concentrated around its center than the cloud around the mean-variance portfolio with a volatility target of 10\%. Since the mean-variance portfolios typically concentrate weights (and risk) in assets with the highest \emph{estimated} Sharpe ratios, estimation error will be particularly detrimental for this framework. Conversely, the risk parity framework handles estimation errors with more success. Once again, the cost of such robustness is generally lower returns.

The right panel of Figure~\ref{fig: cloud_plot} shows histograms of the weight Gini indices of $\w_{RP}$ (red) and $\w_{10\%}$ (blue), computed after each of the 500 simulations. In this exercise, risk parity systematically generates less concentrated weights (lower Gini), alongside the smaller dispersion in population portfolio moments seen in the left panel.

Overall, this example illustrates how mean-variance optimization can concentrate risk and produce portfolios sensitive to estimation error. Spreading that risk through risk budgeting is one possible solution, but one with its own costs: no direct control over expected returns and typically a lower Sharpe ratio. The risk budgeting framework, specialized here to risk parity, was also more robust to estimation error in the population parameters in this exercise.

%% file: tables/tab_calibrated_portfolios.tex
\begin{tabular*}{\linewidth}{@{\extracolsep{\fill}}lccccc}
\toprule
Portfolio & Return & Volatility & Sharpe ratio & Weight Gini & Risk Gini \\
\midrule\addlinespace[2.5pt]
1/n & 9.20\% & 8.49\% & 1.083 & 0.000 & 0.238 \\
Minimum volatility & 5.80\% & 6.51\% & 0.890 & 0.568 & 0.568 \\
Risk Parity & 8.11\% & 7.48\% & 1.084 & 0.184 & 0.000 \\
Tangency & 10.66\% & 8.62\% & 1.236 & 0.533 & 0.624 \\
\bottomrule
\end{tabular*}

%% file: sections/methodology.tex
\section{Our Methodology} \label{sec:our_methodology}
Now, we connect the two frameworks we described and present our methodology. Our motivation is to give the investor the ability to have, at the same time, some control over both individual risk contributions and the minimum expected return a portfolio can achieve.

There are two ways to view our methodology. First, it is a regularized version of the mean-variance approach in which the optimal exposures are tilted to incorporate the investor's desired distribution of risk across assets. Another way of understanding it is a tilt in the risk budgeting portfolio that gives up perfect budgeting in favor of higher expected returns. Our portfolio construction framework is defined by the following optimization problem.

\begin{definition}[The Risk-Budgeted Mean-Variance Portfolio] Given a risk budget $\bb$ with $b_i>0$ and $\sum_{i=1}^d b_i=1$, an endowment $v_0>0$, a minimum required expected return rate $\mu_{\min}$, and a maximum volatility bound $\sigma_{\max}>0$ for the return rate, the Risk-Budgeted Mean-Variance Portfolio (RBMV) is given by $\vv = \frac{v_0}{\sum_{i=1}^{d}v_i^*}\cdot \vv^*$, where $\vv^*$ solves the following optimization program, if a solution exists:
\begin{equation}
    \label{eqn:VRB-targets}
    \begin{array}[t]{rll}
        \min\limits_{\vv \in \mathbb{R}^d_{++}} & \sigma(R(\vv)) \\[0.5ex]
        \text{s.t.} & \sum_{i=1}^d b_i \log(v_i) \ge 0 & \quad [\lambda_v] \\
        & \mu(R(\vv)) \ge \mu_{\min} \sum_{i=1}^d v_i & \quad [\lambda_\mu] \\
        & \sigma(R(\vv)) \le \sigma_{\max} \sum_{i=1}^d v_i\, , & \quad [\lambda_\sigma]
    \end{array}
\end{equation}
where the nonnegative Lagrange multipliers are indicated in brackets.
The corresponding portfolio weights are $\w = \vv/v_0 = \vv^*/\sum_{i=1}^d v_i^*$.
\end{definition}

As in the pure risk budgeting problem, the solution $\vv^*$ need not satisfy $\sum_{i=1}^{d}v_i^* = v_0$. Normalizing it gives a fully invested vector of exposures $\vv = \frac{v_0}{\sum_{i=1}^d v_i^*} \cdot \vv^*$. This scales the dollar risk contributions but leaves the normalized risk shares unchanged. Since the moment constraints are homogeneous of degree one in exposures, the normalized portfolio satisfies $\mu(R(\w))\ge\mu_{\min}$ and $\sigma(R(\w))\le\sigma_{\max}$. The logarithmic constraint fixes the scale of the auxiliary solution $\vv^*$; it need not hold after normalization to the investor's endowment.

The logarithmic constraint, together with the volatility objective, retains the risk budgeting structure of Section~\ref{sec:mv_and_rb}. The second constraint imposes a minimum expected return rate of $\mu_{\min}$, and the last constraint caps return-rate volatility at $\sigma_{\max}$. These moment constraints allow departures from the desired risk budget when exact budgeting is incompatible with the investor's requirements. The program does not explicitly minimize a distance between risk shares and $\bb$, but we use such a distance below to describe the resulting trade-off.

Analyzing the Lagrangian is instructive. Let $\mathcal{L}(\vv; \lambda_v, \lambda_\mu, \lambda_\sigma)$ be the associated Lagrangian. For $i=1,\ldots,d$, we have
\begin{equation}
	\frac{\partial \mathcal{L}(\vv; \lambda_v, \lambda_\mu, \lambda_\sigma)}{\partial v_i} = \frac{\partial \sigma(R(\vv))}{\partial v_i} - \lambda_v \frac{b_i}{v_i} - \lambda_\mu (\mu_i - \mu_{\text{min}}) - \lambda_\sigma \left(\sigma_{\text{max}} - \frac{\partial \sigma(R(\vv))}{\partial v_i}\right)\, .
\end{equation}

As in the logarithmic risk budgeting formulation studied by \cite{daCosta2023risk}, the first constraint binds at an optimum. Here, this follows directly by scaling: if it were slack, we could reduce all exposures proportionally, preserve both moment constraints, and lower the objective until the logarithmic constraint binds. At an optimum satisfying the Karush--Kuhn--Tucker (KKT) conditions, multiplying the stationarity equations by $v_i^*$, summing over assets, and using complementary slackness gives $\lambda_v=\sigma(R(\vv^*))>0$.

If the moment constraints are slack, complementary slackness implies $\lambda_\mu=\lambda_\sigma=0$. In that case, we have perfect risk budgeting. Hence, if $\mu_{\min}$ is low enough and $\sigma_{\max}$ is high enough, our methodology delivers the risk budgeting portfolio from the previous section, nesting that methodology.

The more interesting case arises when the investor's moment requirements exclude the pure risk budgeting portfolio. Positive values of $\lambda_\mu$ or $\lambda_\sigma$ indicate active return or volatility constraints. The additional terms in the stationarity equations generally move the solution away from \eqref{eq:RB-cross-condition}, trading exact risk budgeting for higher expected returns or lower volatility. The resulting departures depend on both these multipliers and the asset-specific terms in the first-order equations.

The moment requirements may also be infeasible. The efficient frontier gives the smallest volatility attainable by a fully invested long-only portfolio for a given return floor. If $\sigma_{\max}$ is below that minimum, or the return floor exceeds the highest attainable return, the feasible set of \eqref{eqn:VRB-targets} is empty. The logarithmic formulation additionally requires strictly positive weights, so a frontier boundary attainable only with zero weights may be approached without being feasible exactly. Under the positive-definiteness assumption of Section~\ref{sec:mv_and_rb}, the program is convex and its solution, if it exists, is unique: minimizing volatility is equivalent to minimizing the strictly convex variance over the same convex feasible set.\footnote{We provide the Julia package \texttt{RiskBudgetingMeanVariance.jl} for computing these portfolios. The source code is available at \url{https://github.com/bfpc/RiskBudgetingMeanVariance.jl}.}

\begin{figure}[t]
  \centering
  \caption{Calibrated RBMV and linear-interpolation paths between risk parity and the 10\%-volatility MV reference. In the left panel, the reference portfolios are red and blue circles, respectively; purple crosses mark RBMV portfolios and grey triangles mark interpolated portfolios. The frontier is black and dashed. The right panel shows the dimensionless L2 distance between normalized risk contributions and the equal-risk budget: RBMV is solid purple and interpolation is dashed grey. Endpoints coincide up to numerical tolerance.}
  \label{fig: RBMV_path}
  \includegraphics[width=\textwidth]{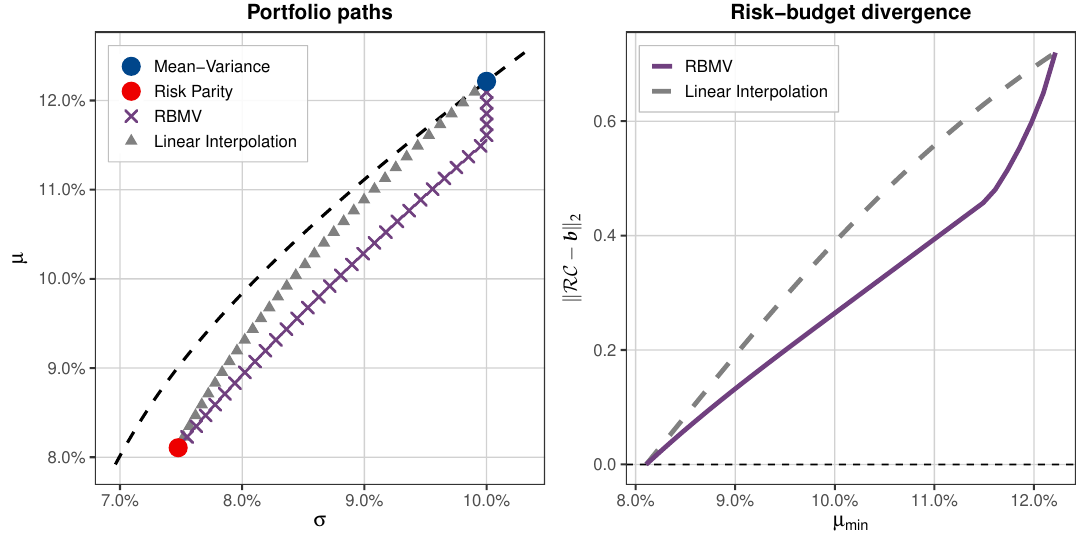}
\end{figure}

We use the calibrated population moments from Section~\ref{sec:mv_and_rb} to illustrate the RBMV portfolio and compare it with the two other frameworks. This is a population-moment exercise, without the sampling error introduced in Section~\ref{sec:adding_estimation_error}. In the left panel of Figure~\ref{fig: RBMV_path}, the efficient frontier is black and dashed. The blue and red circles represent the population mean-variance portfolio with 10\% volatility and the population risk parity portfolio, respectively. Here, $\w_{RP}$ and $\w_{10\%}$ denote these population reference weights. Purple diagonal crosses mark the expected return and volatility of the RBMV portfolios over 35 equally spaced values of $\mu_{\min}$, from $\w_{RP}^\top\mu$ to $\w_{10\%}^\top\mu$. We solve \eqref{eqn:VRB-targets} with $\sigma_{\max}=10\%$ and $\bb=(0.2,0.2,0.2,0.2,0.2)$.

The plotted RBMV path connects the two reference portfolios up to numerical tolerance. At $\mu_{\min}=\w_{RP}^\top\mu$, the risk parity portfolio satisfies the moment bounds, so its appropriately scaled exposures solve the program and deliver exact risk budgeting. As the investor requires higher expected returns, the risk parity weights become infeasible. Along this example's path, the return constraint then binds and the risk shares depart from their target budget.

In this calibrated example, increasing $\mu_{\min}$ initially increases the RBMV portfolio's volatility. Once volatility reaches $\sigma_{\max}$, the path displays a kink and continues upward along the 10\% volatility ceiling. The volatility constraint is then active as well as the return constraint, so further return requirements must be met by adjusting risk shares while holding total volatility at the ceiling.

The right panel of Figure~\ref{fig: RBMV_path} describes these departures using normalized risk contributions. For each solution, we compute the dimensionless distance
\[
D(\vv) \equiv \left\lVert
\frac{1}{\sigma(R(\vv))}
\begin{pmatrix}\RC_1(\vv)\\ \vdots\\ \RC_d(\vv)\end{pmatrix}
-\bb\right\rVert_2.
\]
In the figure's axis label, $\RC$ abbreviates the vector of normalized risk contributions in this expression. This normalization makes the comparison with the proportional budget $\bb$ consistent and makes $D$ invariant to the investor's endowment. The solid purple curve plots $D$ for the RBMV portfolios. It starts exactly at zero because exact risk parity is attainable at the initial return floor.

The purple curve increases as the investor requires higher returns, showing that the final risk shares move further from $\bb$. Its slope describes the trade-off along this path between higher expected returns and proximity to the desired risk budget. This curve is at the heart of our contribution because it informs the investor how much risk budgeting she needs to give up to achieve higher returns. An investor who is very concerned with risk concentration might find the curve too steep and prefer portfolios closer to exact risk budgeting. Alternatively, an investor less concerned with risk concentration might find the trade-off attractive and choose weights closer to the mean-variance reference.

We can therefore read the purple curve as a \emph{cost curve} for higher expected returns: the cost is the divergence from perfect risk budgeting that the investor accepts along the RBMV path. Starting from the risk parity portfolio, moving to a higher return target entails accepting the corresponding value of $D(\vv)$ while keeping the volatility ceiling fixed. The slope measures the additional divergence associated with a small increase in the required expected return. Conversely, reading the curve horizontally shows how much additional expected return is attainable along this path for a given increase in tolerated divergence. A steeper segment therefore means that extra expected return comes at a greater cost in risk budget adherence.

The purple curve also becomes steeper around the point where the volatility ceiling becomes active. This is consistent with the additional volatility-constraint term in the stationarity equations: further return increases must satisfy both moment bounds while moving away from \eqref{eq:RB-cross-condition}. The final portfolio balances three objectives: risk budgeting, a minimum expected return requirement, and a maximum tolerated volatility.

We also compare RBMV with a convex combination of the population risk parity and mean-variance weights,
\[
\w_{\mathrm{lin}}(t)=(1-t)\w_{RP}+t\w_{10\%},\qquad 0\le t\le1.
\]
For each return floor on the grid, we choose $t$ so that $\mu^\top\w_{\mathrm{lin}}(t)=\mu_{\min}$. Grey triangles mark this path in the left panel of Figure~\ref{fig: RBMV_path}. At the interior return targets in this example, interpolation has lower volatility, and hence a higher Sharpe ratio, than RBMV at the same expected return. This illustrates the cost of retaining proximity to the risk budget; an investor concerned only with mean-variance optimality could instead choose a portfolio on the efficient frontier.

Interpolation is restricted to the segment between its two endpoint weight vectors, whereas RBMV optimizes over all exposures satisfying the stated constraints. In this example, interpolation also satisfies both moment bounds: its expected return is linear in $t$, and convexity of volatility keeps it below the 10\% ceiling because both endpoints meet that ceiling. However, the interpolated weights are not chosen by the logarithmic risk budgeting program. In the right panel, the dashed grey curve plots their distance $D$ from $\bb$ for allocations implied by $\w_{\mathrm{lin}}(t)$. At every interior grid point in this example, the solid purple RBMV curve lies below the grey curve, so RBMV attains risk shares closer to the desired budget at the same return target. Using the cost curve interpretation, RBMV delivers the \textit{same increase} in expected return at a \textit{lower cost} in risk budget divergence than linear interpolation at every interior target in this example.

In summary, the RBMV formulation gives the investor a way to tilt a risk budgeting portfolio while imposing a minimum expected return rate and a maximum return-rate volatility. Whenever the program is feasible, the normalized solution meets these moment requirements. The illustrated path makes the trade-off between higher returns and departures from the desired risk budget explicit, helping the investor choose a portfolio consistent with her preferences.

%% file: sections/empirical.tex
\section{Empirical Application} \label{sec:empirical_application}
We study three empirical examples that differ in the type of assets, the number of assets, the data frequency, and the sample period. Example 1 forms portfolios with the 50 largest companies in the S\&P 500 index over time, using daily data from 1946 to 2023. Example 2 uses the ten Fama-French industry portfolios and the U.S. market portfolio at the monthly frequency, from 1946 to 2026. Example 3 invests in six exchange-traded funds (ETFs) covering U.S. equities, Treasury bonds, gold, and commodities, using daily data from 2008 to 2026. In every example, we compare three RBMV portfolios with the mean-variance (MV), Risk Parity, and equally weighted ($1/n$) portfolios. Our goal is to check whether RBMV delivers in practice what Section~\ref{sec:our_methodology} promised: higher returns than Risk Parity, with much lower weight concentration than MV and more granular control over how risk is distributed across assets.

The three examples stress the methodology in different ways. Example 1 is a demanding setting. With $d=50$ assets, each estimation window requires 50 expected returns and 1,275 distinct variances and covariances. Moreover, all assets are large U.S. companies exposed to the same market risk, which leaves less room for diversification. Example 2 is home turf for MV. Each industry portfolio already averages returns across many stocks, so firm-specific shocks largely wash out and returns are less prone to the extreme moves of individual stocks. With only 11 assets, the moments are also easier to estimate, and concentrating the portfolio in a few assets is less dangerous because each asset is itself a diversified portfolio. Example 3, in turn, is the home turf of Risk Parity. \cite{Qian2005RiskParity} coined the term ``risk parity'', and we choose the assets of this example following his account of the building blocks of a risk parity portfolio, described at length in \cite{Qian2016Book}.

\subsection{Data} \label{sec:data}

\paragraph{Example 1: S\&P 500 stocks.} Our first example uses daily data from the Center for Research in Security Prices (CRSP), combined with the historical composition of the S\&P 500 index. The investable asset is a company rather than a security. We add up the market capitalization of all share classes of a company and, for companies with more than one share class, compute the daily company return as the average of the returns of its securities, weighted by their market capitalization on the previous day. Security returns are computed from CRSP prices adjusted for splits. At the end of each month, the investable universe contains the 50 companies with the largest market capitalization among the current members of the S\&P 500 index. The universe is therefore rebuilt every month using only information available at that date. The risk-free rate is the daily rate from Kenneth French's data library.\footnote{\url{https://mba.tuck.dartmouth.edu/pages/faculty/ken.french/data_library.html}} The first portfolios are formed at the end of January 1946, and the realized returns run from February 1946 to December 2023, for a total of 935 months.

\paragraph{Example 2: Industry portfolios.} Our second example uses the monthly value-weighted returns of the ten Fama-French industry portfolios, together with the return on the U.S. market portfolio and the one-month risk-free rate, all from Kenneth French's data library. The market return is the sum of the market excess return and the risk-free rate. This universe of $d=11$ assets is one of the data sets studied by \cite{demiguel2009optimal}. Although the data begin in July 1926, we start both U.S. equity examples in January 1946, so that their evaluation periods begin after the Great Depression and the Second World War. The first portfolios use the 120 monthly returns from February 1936 to January 1946, and the realized returns run from February 1946 to June 2026, for a total of 965 months.

\paragraph{Example 3: Multi-asset ETFs.} Our third example uses daily prices of six U.S.-listed ETFs from Yahoo Finance, adjusted for splits and distributions, and the daily risk-free rate from Kenneth French's data library. The choice of assets follows \cite{Qian2016Book}, who argues that a risk parity portfolio should at least balance its exposures to three primary sources of risk premium: the equity risk premium, the interest rate risk premium, and the inflation risk premium (pp.~17--19). We therefore hold two equity funds, SPY (U.S. large caps) and IWM (U.S. small caps); two Treasury funds, IEF (maturities of 7 to 10 years) and TLT (maturities above 20 years); and two funds exposed to gold and commodities, GLD (physical gold) and GSG (commodity futures tracking the S\&P GSCI, the commodity index preferred by \cite{Qian2016Book}). We leave out corporate and high-yield bonds, which carry equity risk and are therefore poor proxies for interest rate exposure \citep[p.~18]{Qian2016Book}, and international equities, whose currency exposure \cite{Qian2016Book} argues should be hedged (p.~19). We also leave out short-term Treasuries, whose cash-like volatility would let them dominate capital allocations under equal risk budgets while adding little interest rate exposure. GSG is the youngest of the six funds, so the common sample begins shortly after its inception in July 2006. With 504 daily observations in each estimation window, the first portfolios are formed at the end of July 2008, and the realized returns run from August 2008 to July 2026, for a total of 216 months.

\subsection{Common Features of the Trading Exercises} \label{sec:trading_design}

All three exercises follow the same design. At the end of each month $t$, we estimate the vector of expected excess returns $\widehat{\mu}_t$ as the sample average, and the covariance matrix $\widehat{\Sigma}_t$ as the sample covariance matrix of the most recent excess returns: 504 daily observations (about two years) in Examples 1 and 3, and 120 monthly observations in Example 2, in this case following \cite{demiguel2009optimal}. Using these estimates, we compute the target weights of each strategy and trade into them at the month-end close. The new weights earn their first return in month $t+1$, so no portfolio uses information that was unavailable when it was formed.

We compare six strategies, all of them long-only and fully invested:
\begin{itemize}
    \item \emph{Mean-variance (MV)}: the portfolio with the highest estimated expected return subject to a volatility ceiling,
    \[
    \max_{\w \geq 0}\; \widehat{\mu}_t^\top \w \qquad \text{s.t.} \qquad \sum_{i=1}^d w_i = 1, \qquad \sqrt{\w^\top \widehat{\Sigma}_t \w} \leq \sigma_{\max,t}.
    \]
    This is the return maximization version of problem~\eqref{eqn:Markowitz-ret-target} mentioned in Section~\ref{sec:Markowitz}. We set $\sigma_{\max,t} = \max\{20\%,\, \sigma_{\mathrm{MinVol},t} + 2\%\}$, where $\sigma_{\mathrm{MinVol},t}$ is the estimated volatility of the long-only minimum-volatility portfolio. The ceiling is therefore 20\% per year unless even the least volatile portfolio comes within two percentage points of it. This happens on 69 of the 935 formation dates in Example 1 and never in Examples 2 and 3.
    \item \emph{Risk Parity}: the risk budgeting portfolio of Proposition~\ref{prop:RB-opim-old}, computed with $\widehat{\Sigma}_t$ and the equal budget $\bb = (1/d, \ldots, 1/d)$.
    \item \emph{RBMV $\alpha/(1-\alpha)$}: the solution of problem~\eqref{eqn:VRB-targets} with the equal budget $\bb$, the same volatility ceiling $\sigma_{\max,t}$, and the return floor
    \[
    \mu_{\min,t} = \alpha\, \widehat{\mu}_t^\top \w_{MV,t} + (1-\alpha)\, \widehat{\mu}_t^\top \w_{RP,t},
    \]
    where $\w_{MV,t}$ and $\w_{RP,t}$ are the MV and Risk Parity weights formed at the same date. We use $\alpha \in \{0.8, 0.5, 0.3\}$ and label the resulting portfolios RBMV 80/20, RBMV 50/50, and RBMV 30/70. The floor sits a fraction $\alpha$ of the way from the estimated expected return of Risk Parity to that of MV, so it adapts to the investment opportunities available at each date.
    \item \emph{$1/n$}: equal weights on all assets, which requires no estimation.
\end{itemize}

MV, Risk Parity, and the three RBMV portfolios use the same estimates $\widehat{\mu}_t$ and $\widehat{\Sigma}_t$. Since the estimated expected return of MV always exceeds that of Risk Parity, the Risk Parity portfolio never meets the RBMV return floor. Indeed, the floor binds at every formation date in all three examples, so the RBMV portfolios always give up some proximity to the risk budget in exchange for a higher expected return.

Each strategy is run as a managed, self-financing portfolio. Its net asset value (NAV) starts at one when the first portfolio is formed, and there are no deposits or withdrawals. Between rebalancing dates, the weights drift with realized returns. At the end of month $t$, the portfolio trades from its drifted weights $\tilde{\w}_t$ to the new target $\w_t$, and we measure its one-way turnover as
\[
\tau_t = \frac{1}{2} \sum_{i} \left|w_{i,t} - \tilde{w}_{i,t}\right|,
\]
where the sum runs over every asset held before or after the trade. Trading is costless in this baseline; we study transaction costs in Section~\ref{sec:transaction_costs}.

We evaluate each strategy using its realized monthly returns, computed from month-end NAVs. We report the annualized average return (12 times the mean monthly return), the annualized volatility ($\sqrt{12}$ times the standard deviation of monthly returns), and the annualized Sharpe ratio ($\sqrt{12}$ times the ratio between the mean and the standard deviation of monthly returns in excess of the risk-free rate). We also report the average monthly turnover and the average Gini index of the target weights, defined as in Section~\ref{sec:mv_and_rb}.

Our main results use the sample covariance matrix. Section~\ref{sec:robustness} shows that they are robust to two shrinkage estimators of the covariance matrix.

\subsection{Portfolio Characteristics} \label{sec:portfolio_characteristics}

Table~\ref{tab:performance-sample-preview} reports full-sample statistics for the six strategies in the three examples. Three patterns hold in every example. First, the RBMV portfolios sit between MV and Risk Parity: moving from MV to RBMV 80/20, 50/50, 30/70, and then to Risk Parity, volatility, turnover, and weight concentration all decline. The only exception is that RBMV 30/70 has a slightly lower weight Gini than Risk Parity in Example 3 (0.25 against 0.26). Second, every RBMV portfolio earns a higher average return than Risk Parity. Third, the RBMV portfolios trade much less frequently than MV. The turnover of RBMV 30/70, for instance, is 33\%, 32\%, and 23\% of the turnover of MV in Examples 1, 2, and 3, respectively.

\begin{table}[t]
  \centering
  \footnotesize
  \caption{Full-sample average managed-portfolio performance using the sample covariance estimator. Average Return, Volatility, and Sharpe Ratio are annualized. Monthly Turnover is average monthly one-way turnover (half-L1); Target-Weight Gini is averaged across implemented allocations.}
  \label{tab:performance-sample-preview}
  \input{tables/tab_performance_sample.tex}
\end{table}

Example 1 shows how severe estimation error can be when there are many assets. At formation, the estimated expected excess return of the MV portfolio averages 36.6\% per year, almost five times the average excess return of 7.5\% per year that it actually earned. Acting on these estimates, MV holds a median of only five of the 50 available stocks, and its average weight Gini is 0.93. The RBMV portfolios still deliver what we promised. Their average returns range from 8.32\% to 10.43\%, against 7.50\% for Risk Parity and 7.49\% for $1/n$, and their Sharpe ratios, between 0.32 and 0.37, are all higher than those of Risk Parity (0.28) and $1/n$ (0.26). RBMV 80/20 nearly matches the Sharpe ratio of MV (0.37 against 0.38) with lower volatility, 28\% less turnover, and a much lower weight Gini (0.68 against 0.93). RBMV 50/50 trades less than half as much as MV (14.28\% against 30.61\% per month) and still earns nearly half of the return premium of MV over Risk Parity. RBMV 30/70 dominates $1/n$ in the mean-volatility sense, with a higher average return (8.32\% against 7.49\%) and a lower volatility (14.24\% against 14.54\%).

Example 2 confirms that industry portfolios are favorable ground for MV, which earns the highest average return of all strategies, 13.01\%. MV is also extremely concentrated: it invests in a single asset on 537 of its 966 formation dates. This is less harmful than it would be in Example 1, because each asset is itself a diversified portfolio. The RBMV portfolios again earn more than Risk Parity, between 11.98\% and 12.52\% against 11.92\%, and their Sharpe ratios, between 0.48 and 0.57, are all higher than that of MV (0.47). They achieve this with a fraction of the turnover of MV, between 2.32\% and 6.45\% per month against 7.24\%. Risk Parity has the highest Sharpe ratio in this example, and $1/n$ is a strong competitor, in line with the evidence of \cite{demiguel2009optimal}.

Example 3 is the most striking. On the home turf of Risk Parity, every RBMV portfolio earns a higher average return than all three competitors: between 6.88\% and 7.64\%, against 6.45\% for MV, 5.72\% for Risk Parity, and 6.50\% for $1/n$. RBMV 50/50 and 30/70 also improve on the Sharpe ratio of Risk Parity (0.60 and 0.65 against 0.59), and RBMV 80/20 improves substantially on that of MV (0.50 against 0.32). MV fares poorly in this example: it invests in a single ETF on 129 of its 217 formation dates, has the highest volatility, and earns less than $1/n$. RBMV 30/70, in particular, earns 1.16 percentage points more per year than Risk Parity with a weight Gini that is no higher, and with a monthly turnover of 4.45\%, less than a quarter of the 19.70\% of MV.

\begin{figure}[!t]
  \centering
  \caption{Managed-portfolio NAV using the sample covariance estimator. NAV is plotted on a logarithmic scale, and grey bands mark NBER recessions. Each panel uses independent axes.}
  \label{fig:nav-sample-preview}
  \includegraphics[width=\textwidth]{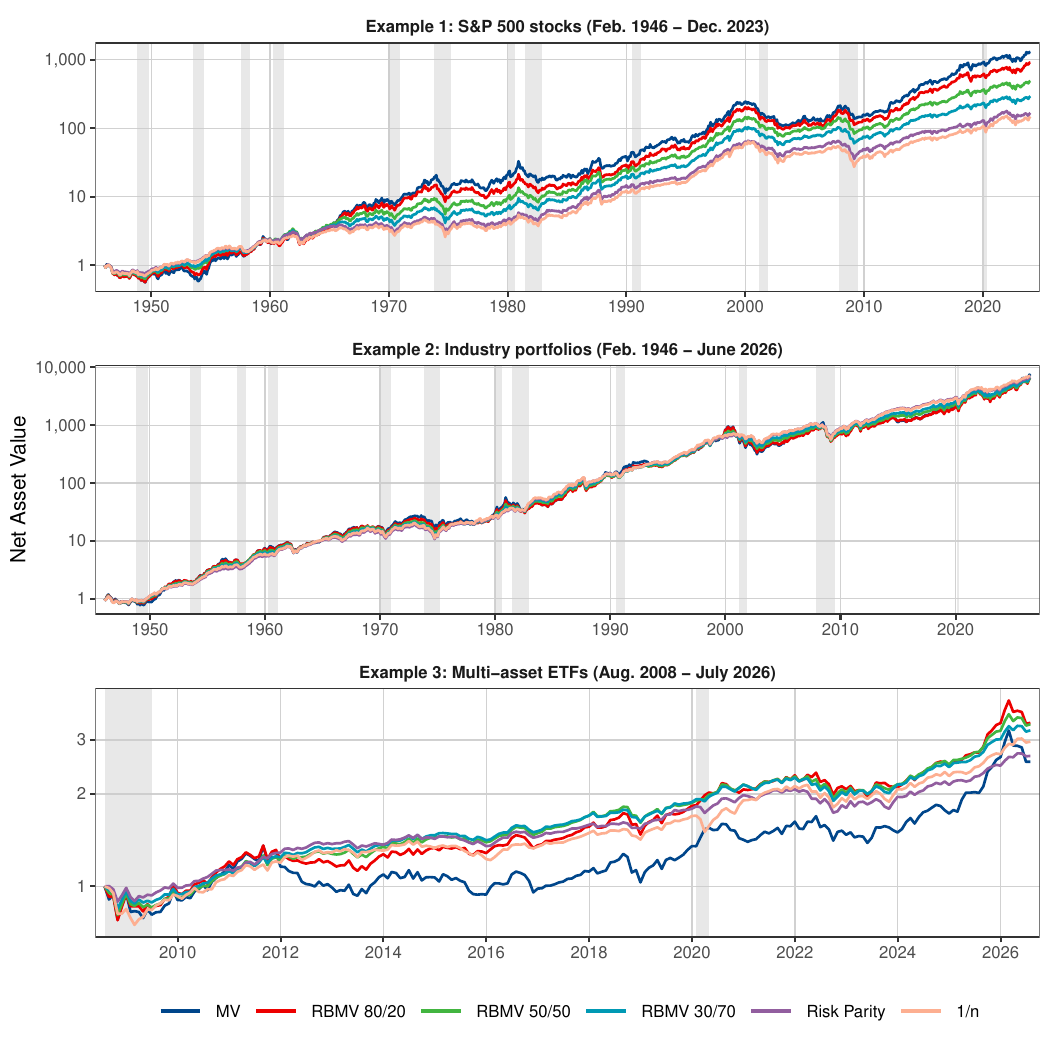}
\end{figure}

Figure~\ref{fig:nav-sample-preview} shows how these returns accumulate over time. Each line is the NAV, on a logarithmic scale, of one dollar invested when the first portfolio is formed. In Example 1, the strategies separate in the 1960s, and their ranking is stable from then on. One dollar invested at the end of January 1946 grows to \$907, \$488, and \$291 under RBMV 80/20, 50/50, and 30/70, respectively, against \$167 under Risk Parity and \$147 under $1/n$. MV ends at \$1,295, but, as we show below, it pays for this with deeper drawdowns and much higher turnover. In Example 3, the three RBMV portfolios finish with the highest terminal wealth, between \$3.22 and \$3.41, against \$2.66 for Risk Parity, \$2.96 for $1/n$, and \$2.55 for MV, which falls behind early in the sample and never catches up. In Example 2, terminal wealth is nearly identical across the six strategies.

\begin{figure}[!t]
  \centering
  \caption{Cumulative 36-month managed-portfolio returns using the sample covariance estimator. Each observation covers 36 consecutive realized months, and grey bands mark NBER recessions. Each panel uses independent axes.}
  \label{fig:rolling36-sample-preview}
  \includegraphics[width=\textwidth]{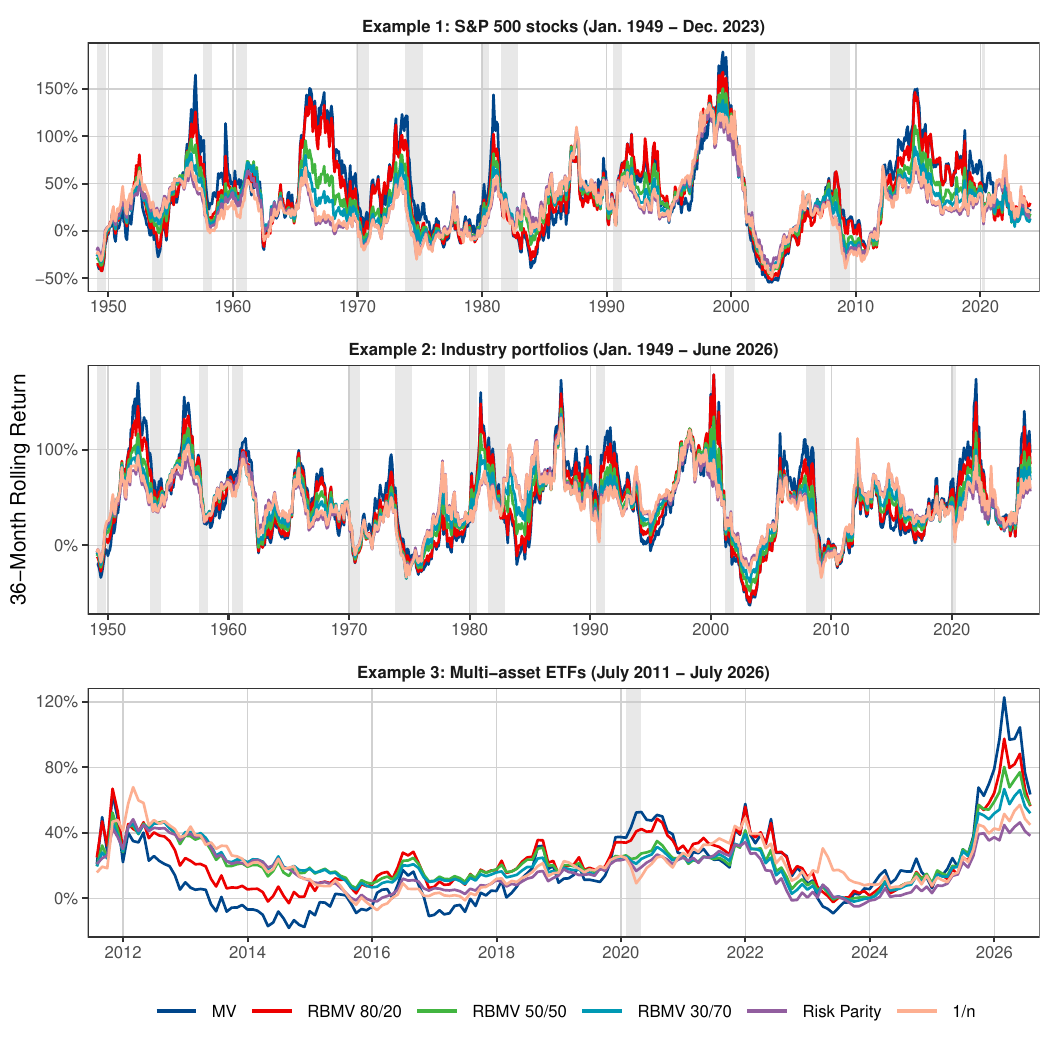}
\end{figure}

Figure~\ref{fig:rolling36-sample-preview} reports the cumulative return over every window of 36 consecutive months, which tells us whether the advantage of RBMV is persistent or concentrated in a few episodes. In Example 1, the RBMV portfolios beat Risk Parity in 60\% to 62\% of the 900 three-year windows, and their median three-year returns are 34\%, 32\%, and 29\%, against 25\% for Risk Parity and 24\% for $1/n$. The largest gaps relative to Risk Parity open in strong markets, such as the late 1950s, the mid-1960s, and the mid-2010s, while all strategies lose money in the bear market of the early 2000s. In Example 3, the advantage is even more persistent. RBMV 30/70 beats Risk Parity in 91\% of the 181 windows, and RBMV 80/20 and 50/50 do so in 77\% and 78\% of them. The three-year return of an RBMV portfolio is negative in at most 4 of the 181 windows, against 44 windows for MV.

\begin{figure}[!t]
  \centering
  \caption{Managed-portfolio drawdowns using the sample covariance estimator. Drawdown is computed from published ending NAV relative to its running maximum, and grey bands mark NBER recessions. Each panel uses independent axes.}
  \label{fig:drawdown-sample-preview}
  \includegraphics[width=\textwidth]{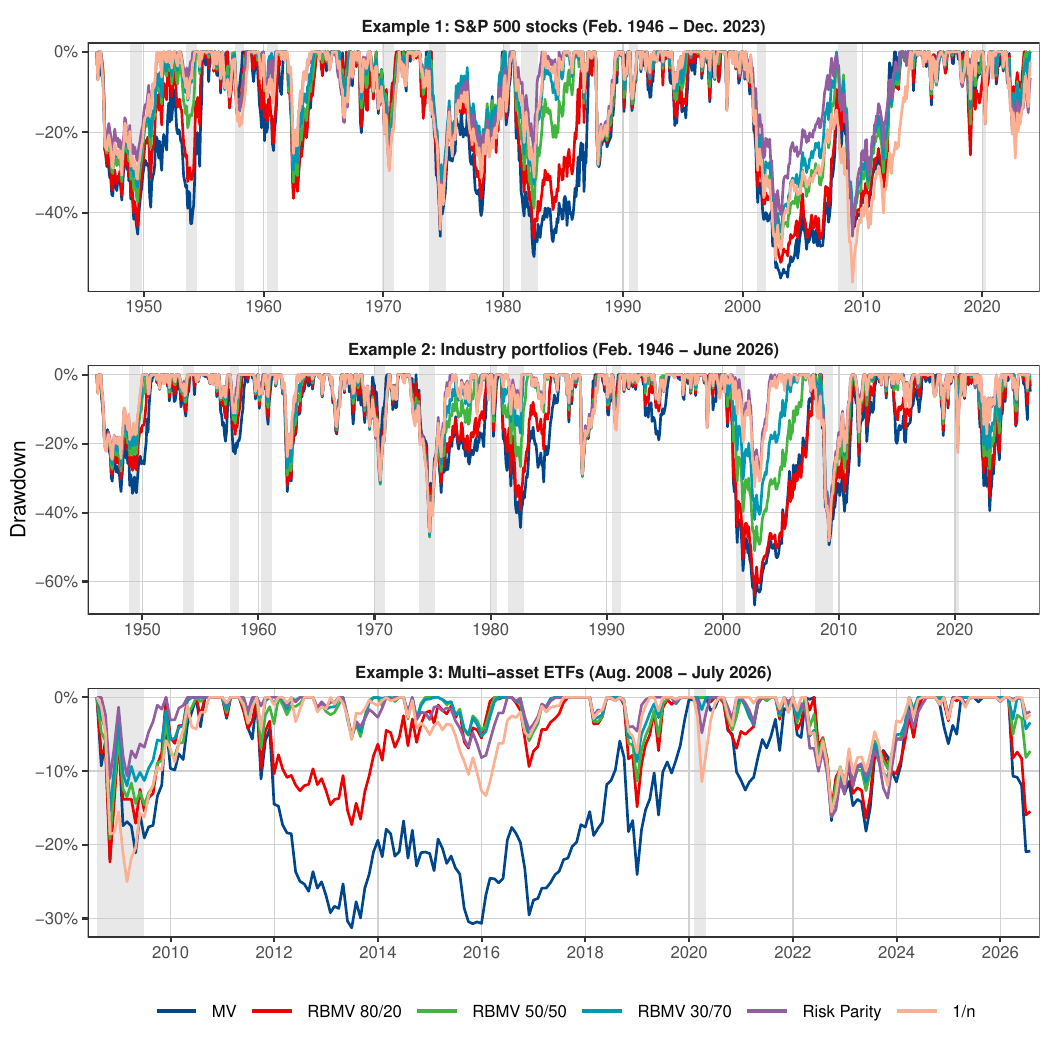}
\end{figure}

Figure~\ref{fig:drawdown-sample-preview} plots drawdowns, the percentage loss of each NAV relative to its previous peak, and shows how the strategies behave in crises. The RBMV portfolios suffer much smaller losses than MV. In Example 1, the maximum drawdown over the full sample is 56.2\% for MV, against 52.3\%, 47.6\%, and 45.1\% for RBMV 80/20, 50/50, and 30/70. In Example 2, MV loses up to 66.9\%, against 63.9\%, 51.1\%, and 46.5\%, and in Example 3, it loses up to 31.3\%, against 22.3\%, 19.2\%, and 16.0\%. In Examples 1 and 3, RBMV 30/70 has the smallest maximum drawdown of all six strategies, below those of Risk Parity (45.8\% and 16.2\%) and $1/n$ (57.3\% and 25.0\%).

The RBMV portfolios also hold up better than Risk Parity and $1/n$ in several crises. During the 2007--2009 financial crisis in Example 1, their deepest drawdowns range from 42.3\% to 44.7\%, against 45.8\% for Risk Parity and 57.3\% for $1/n$. In the COVID-19 crash of 2020, every RBMV portfolio in Examples 1 and 2, as well as RBMV 50/50 and 30/70 in Example 3, loses less than both Risk Parity and $1/n$. In the 2022 market decline in Example 1, the RBMV drawdowns reach between 18.1\% and 20.8\%, against 24.0\% for Risk Parity and 26.4\% for $1/n$. In Example 3, MV loses 31.3\% between 2011 and 2016, while RBMV 50/50 and 30/70 never lose more than 6.9\% and 5.3\%, respectively, less than Risk Parity (8.2\%). Risk Parity, in turn, has the shallowest drawdowns of all strategies in the bear market of the early 2000s in Examples 1 and 2, and in the 2008 financial crisis in Example 3.

Taken together, Table~\ref{tab:performance-sample-preview} and Figures~\ref{fig:nav-sample-preview}--\ref{fig:drawdown-sample-preview} show that RBMV delivers what Section~\ref{sec:our_methodology} promised. In all three examples, the RBMV portfolios earn higher average returns than Risk Parity, while trading much less and holding much less concentrated portfolios than MV. These gains do not come with larger losses: the RBMV portfolios lose much less than MV in crises and, in several episodes, less than Risk Parity and $1/n$. Lowering $\alpha$ reduces volatility, turnover, and concentration, so the investor can choose how close to Risk Parity to stay. The size of the gains depends on the setting. They are largest where estimation error makes MV fragile, as in Example 1, or where ignoring expected returns is costly for Risk Parity, as in Example 3, and smallest where MV plays at home, as in Example 2.

\subsection{Transaction Costs} \label{sec:transaction_costs}

The returns above ignore trading costs, which penalize strategies with high turnover. Rather than choosing a particular cost level, we ask how expensive trading would have to be for an investor to prefer Risk Parity to a strategy with higher returns. Suppose that trading costs a constant fraction $c$ of each dollar bought or sold. At a rebalancing date, the amount traded per dollar of NAV is $\sum_i |w_{i,t} - \tilde{w}_{i,t}| = 2\tau_t$, so strategy $s$ pays $2c\,\tau_{s,t}$ in month $t$. Let $\bar{r}_s$ and $\bar{\tau}_s$ denote the average monthly return and the average monthly turnover of strategy $s$ over the sample. Net of costs, its average monthly return is $\bar{r}_s - 2c\,\bar{\tau}_s$. The \emph{break-even cost} $c^*_s$ equates this net return to that of Risk Parity, which also pays for its own trades:
\[
\bar{r}_s - 2c^*_s\,\bar{\tau}_s = \bar{r}_{RP} - 2c^*_s\,\bar{\tau}_{RP}
\qquad \Longrightarrow \qquad
c^*_s = \frac{\bar{r}_s - \bar{r}_{RP}}{2\left(\bar{\tau}_s - \bar{\tau}_{RP}\right)}.
\]
Every strategy trades more than Risk Parity in our examples, so an investor facing a cost below $c^*_s$ earns more with strategy $s$ than with Risk Parity, even after paying for the additional trading. The break-even cost is the extra return a strategy earns per unit of extra trading. A higher $c^*_s$ therefore means that the strategy converts trading into returns more efficiently.

To see how the formula works, take RBMV 50/50 in Example 1. Its average return exceeds that of Risk Parity by 1.66 percentage points per year, or 0.139 percentage points per month, and its average monthly turnover exceeds that of Risk Parity by 8.77 percentage points. Hence, $c^* = 0.139/(2 \times 8.77) \approx 0.0079$, or 79.0 basis points per dollar traded.

\begin{figure}[!t]
  \centering
  \caption{Break-even proportional transaction costs relative to Risk Parity using the sample covariance estimator. For each example and strategy, the bar is the constant cost per dollar traded, charged on purchases and sales, at which the strategy's arithmetic average monthly return equals that of Risk Parity after accounting for both portfolios' turnover. Costs are reported in basis points.}
  \label{fig:break-even-sample-preview}
  \includegraphics[width=\textwidth]{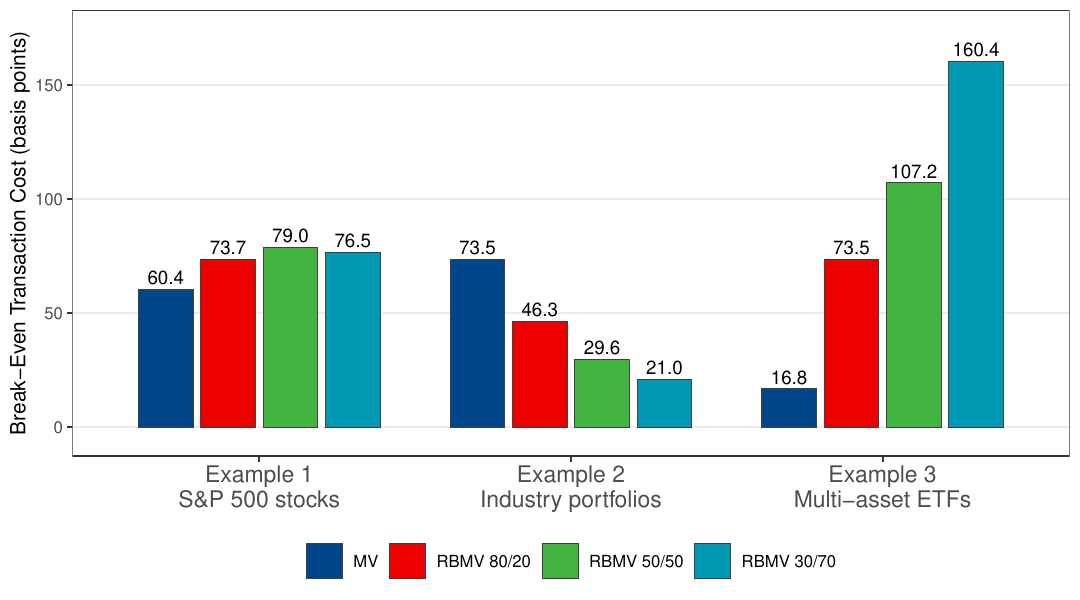}
\end{figure}

Figure~\ref{fig:break-even-sample-preview} reports the break-even costs of MV and the three RBMV portfolios. In Example 1, the break-even costs of RBMV 80/20, 50/50, and 30/70 are 73.7, 79.0, and 76.5 basis points, all above the 60.4 basis points of MV: per unit of extra trading, the RBMV portfolios buy more return than MV. These are large numbers. A cost of 79 basis points per dollar traded means paying about 1.6\% for a round trip, that is, for buying a stock and later selling it. \cite{jones2002century} measures the one-way cost of trading U.S. stocks as half the quoted bid-ask spread on Dow Jones stocks plus the average one-way commission on NYSE stocks. He finds that this cost has been below 50 basis points every year from 1991 to 2000, the end of his sample. The break-even costs of the RBMV portfolios are about one and a half times this level. They are, however, below the costs of at least 1\% that \cite{jones2002century} documents for the period of fixed commissions between 1953 and 1975.

In Example 2, MV has the highest break-even cost, 73.5 basis points, consistent with industry portfolios being favorable ground for MV. The break-even costs of RBMV 80/20, 50/50, and 30/70 are 46.3, 29.6, and 21.0 basis points. They are smaller because, as Table~\ref{tab:performance-sample-preview} shows, the return advantage of RBMV over Risk Parity is thin in this example.

Example 3 provides the sharpest contrast between MV and RBMV. The small return advantage of MV over Risk Parity disappears once trading costs exceed 16.8 basis points, while the break-even costs of RBMV 80/20, 50/50, and 30/70 are 73.5, 107.2, and 160.4 basis points. An investor would have to pay more than 1\% per dollar traded, over twice the post-1991 cost of trading U.S. stocks reported by \cite{jones2002century}, to prefer Risk Parity to RBMV 50/50 or 30/70.

Transaction costs therefore do not overturn the conclusions of Section~\ref{sec:portfolio_characteristics}. Because the RBMV portfolios trade much less than MV, their return advantage over Risk Parity survives costs that are high by modern standards. In Examples 1 and 3, Risk Parity catches up with an RBMV portfolio only if trading costs exceed 73 basis points per dollar traded, and MV has a lower break-even cost than every RBMV portfolio. Only in Example 2, where the gross return advantage of RBMV is thin, would costs of 21 to 46 basis points close the gap.

\subsection{Risk Control: Distance to the Risk Budget} \label{sec:risk_budget_distance}

\begin{figure}[!t]
  \centering
  \caption{Trailing six-calendar-month average L2 distance from the equal-risk budget using the sample covariance estimator. Distances use saved estimated risk shares at formation, including the terminal target; they are not realized risk contributions. The initial incomplete windows are not plotted. The $1/n$ diagnostic uses the same estimator, grey bands mark NBER recessions, and panels share the same y limits with independent date axes. Panel periods cover all saved formation dates.}
  \label{fig:risk-distance-sample-preview}
  \includegraphics[width=\textwidth]{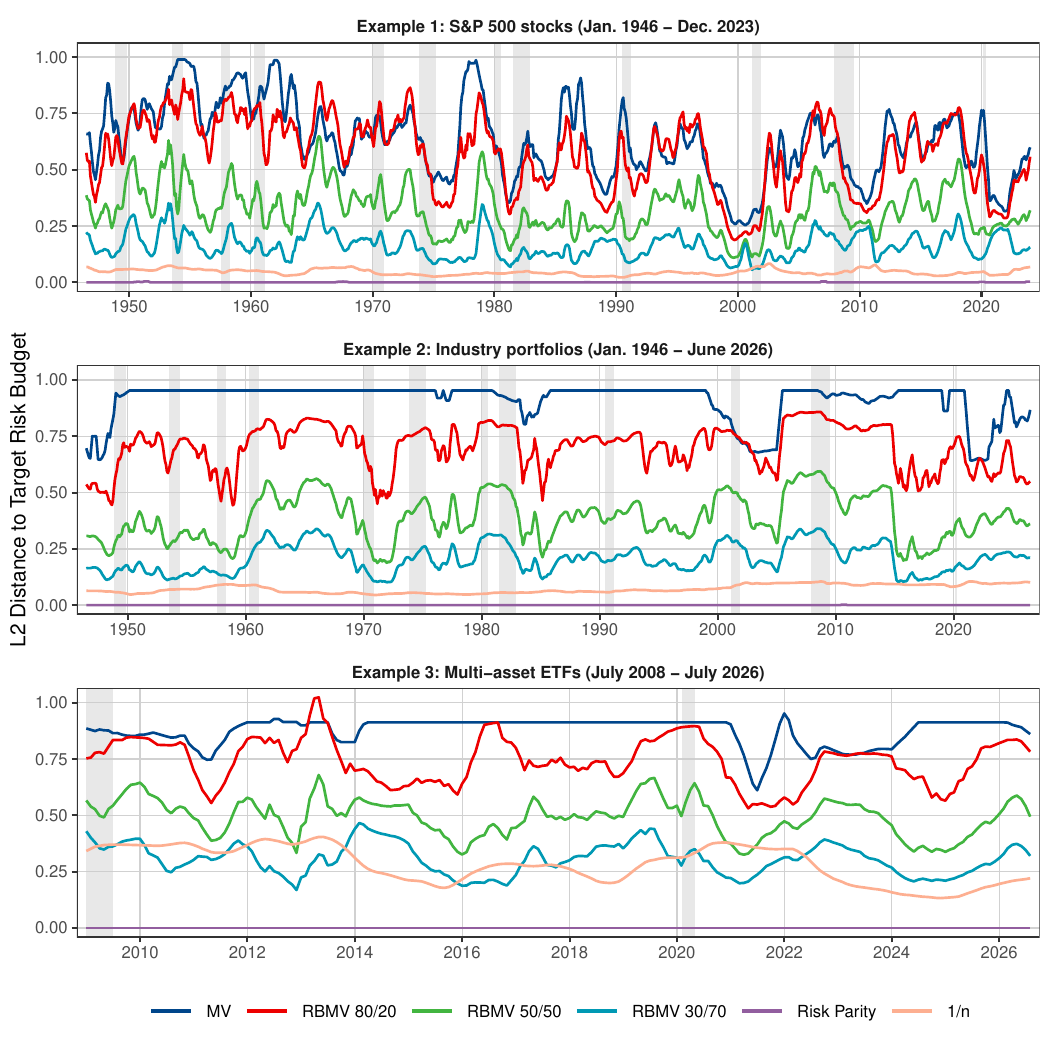}
\end{figure}

Turnover and drawdowns are realized outcomes. Our methodology, however, also promises ex-ante control over how risk is distributed across assets. To measure it, we use the distance $D$ from Section~\ref{sec:our_methodology}. At each formation date $t$ and for each strategy, we compute the risk contributions of the target weights using the estimated covariance matrix $\widehat{\Sigma}_t$, normalize them by the estimated portfolio volatility, and measure their Euclidean distance to the equal risk budget $\bb = (1/d, \ldots, 1/d)$:
\[
D_t(\w) \equiv \left\lVert
\frac{1}{\w^\top \widehat{\Sigma}_t \w}
\begin{pmatrix} w_1 (\widehat{\Sigma}_t \w)_1 \\ \vdots \\ w_d (\widehat{\Sigma}_t \w)_d \end{pmatrix}
- \bb \right\rVert_2.
\]
Each entry of the vector is the risk contribution $\RC_i$ of Section~\ref{sec:mv_and_rb} divided by the portfolio volatility, both evaluated at $\widehat{\Sigma}_t$.
This is the quantity the investor controls when choosing the portfolio, not the contribution of each asset to the realized volatility. Figure~\ref{fig:risk-distance-sample-preview} plots the average of $D_t$ over the six most recent formation dates, which smooths month-to-month noise.

Two reference values help to read the figure. Risk Parity has $D_t = 0$ by construction. At the other extreme, a portfolio fully invested in a single asset has normalized risk contributions $(1, 0, \ldots, 0)$ and $D_t = \sqrt{(d-1)/d}$, which equals 0.99, 0.95, and 0.91 in Examples 1, 2, and 3, respectively. The MV curve sits at this level for long periods in Examples 2 and 3, reflecting the single-asset portfolios discussed in Section~\ref{sec:portfolio_characteristics}. Because risk contributions can be negative in the RBMV framework, $D_t$ can exceed this value, as RBMV 80/20 briefly does in 2013 in Example 3.

The main message of Figure~\ref{fig:risk-distance-sample-preview} is the ordering of the curves. At every formation date in all three examples, RBMV 30/70 is closer to the risk budget than RBMV 50/50, which in turn is closer than RBMV 80/20. Over the full samples, the average distance of RBMV 80/20, 50/50, and 30/70 is 0.57, 0.32, and 0.16 in Example 1; 0.70, 0.39, and 0.21 in Example 2; and 0.74, 0.49, and 0.31 in Example 3. The corresponding averages for MV are 0.63, 0.91, and 0.88, and MV is farther from the budget than RBMV 80/20 on 70\%, 98\%, and 90\% of the formation dates, respectively. In Example 1, the MV and RBMV 80/20 curves are close to each other and occasionally cross. This ordering is the empirical counterpart of the cost curve in Figure~\ref{fig: RBMV_path}: the higher the expected return the investor requires, the larger the departure from the risk budget the investor has to accept. The choice of $\alpha$ sets where the investor stands on this trade-off, and Section~\ref{sec:portfolio_characteristics} shows that the additional expected return was indeed realized out of sample.

The $1/n$ portfolio provides a useful contrast. Equal weights do not equalize risk contributions, but they come close in Examples 1 and 2, where the average distance of $1/n$ is 0.05 and 0.07, respectively. In Example 3, the assets differ widely in volatility: the estimated volatility of IEF averages 6.8\% per year, against 18.7\% for SPY and 22.7\% for GSG. The $1/n$ portfolio is then 0.28 away from the risk budget on average, nearly as far as RBMV 30/70 (0.31), which earns a higher return than $1/n$. This is one more reason why Example 3 is the natural ground for Risk Parity.

Overall, the three examples paint a consistent picture, and RBMV delivers what we promised in Section~\ref{sec:our_methodology}. First, it earns higher returns than Risk Parity: every RBMV portfolio beats Risk Parity in average return in every example, by up to 2.9 percentage points per year in Example 1 and 1.9 percentage points in Example 3. Second, it avoids the main costs of MV: the RBMV portfolios trade a fraction of what MV trades, hold far less concentrated portfolios, and suffer much smaller drawdowns, and their advantage over Risk Parity survives transaction costs well above modern levels in Examples 1 and 3. Third, it gives the investor control over how risk is distributed across assets: the distance to the risk budget is ordered by the return requirement at every formation date, so the investor knows in advance how much risk budgeting is given up for each increment of expected return. The examples also show where the methodology adds the most: when estimation error makes MV fragile, as with the 50 stocks of Example 1, and when the disregard of Risk Parity for expected returns leaves returns on the table, as with the ETFs of Example 3.

\subsection{Robustness Checks} \label{sec:robustness}

Our results so far use the sample covariance matrix, which is a noisy estimator when the number of assets is large relative to the number of observations, as in Example 1. Shrinkage estimators reduce this noise by pulling the sample covariance matrix toward a more structured estimate. We repeat all exercises with two of them: the linear shrinkage estimator of \cite{ledoit2004well}, which takes a weighted average of the sample covariance matrix and a multiple of the identity matrix, and the analytical nonlinear shrinkage estimator of \cite{ledoit2020analytical}, which keeps the eigenvectors of the sample covariance matrix and shrinks each of its eigenvalues separately. Expected returns are still sample averages, and everything else is unchanged. Tables~\ref{tab:performance-linear-preview} and~\ref{tab:performance-nl-preview} in Appendix~\ref{app:tables} report the performance statistics, and Appendix~\ref{app:figures} collects the break-even costs, NAVs, drawdowns, rolling returns, and distances to the risk budget.

The results are nearly identical to those obtained with the sample covariance matrix. Under both estimators, every RBMV portfolio still earns a higher average return than Risk Parity in every example: for instance, between 8.38\% and 10.50\% against 7.50\% in Example 1 with linear shrinkage, and between 6.89\% and 7.63\% against 5.73\% in Example 3 with nonlinear shrinkage. RBMV 50/50 and 30/70 still have higher Sharpe ratios than Risk Parity in Example 3, every RBMV portfolio still has a higher Sharpe ratio than MV in Example 2, and volatility, turnover, and weight concentration follow the same pattern as in Table~\ref{tab:performance-sample-preview}. Figure~\ref{fig:break-even-shrinkage-preview} shows the same pattern of break-even costs as Figure~\ref{fig:break-even-sample-preview}. In Examples 1 and 3, every RBMV portfolio has a higher break-even cost than MV, ranging from 68.9 to 160.3 basis points, while in Example 2 the break-even costs of RBMV range from 14.9 to 45.5 basis points. Finally, the distances to the risk budget keep their ordering: under both estimators, RBMV 30/70 is closer to the budget than RBMV 50/50, which is closer than RBMV 80/20, at every formation date in all three examples.

%% file: tables/tab_performance_sample.tex
\begin{tabular*}{\linewidth}{@{\extracolsep{\fill}}lcccccc}
\toprule
Statistic & MV & RBMV 80/20 & RBMV 50/50 & RBMV 30/70 & Risk Parity & 1/n \\
\midrule\addlinespace[2.5pt]
\multicolumn{7}{c}{{Example 1: S\&P 500 stocks (Feb. 1946--Dec. 2023)}} \\[2.5pt]
\midrule\addlinespace[2.5pt]
Average Return & 11.14\% & 10.43\% & 9.17\% & 8.32\% & 7.50\% & 7.49\% \\
Volatility & 19.58\% & 18.22\% & 15.43\% & 14.24\% & 13.52\% & 14.54\% \\
Sharpe Ratio & 0.38 & 0.37 & 0.35 & 0.32 & 0.28 & 0.26 \\
Monthly Turnover & 30.61\% & 22.09\% & 14.28\% & 9.98\% & 5.51\% & 5.10\% \\
Target-Weight Gini & 0.93 & 0.68 & 0.47 & 0.34 & 0.17 & 0.00 \\
\midrule\addlinespace[2.5pt]
\multicolumn{7}{c}{{Example 2: Industry portfolios (Feb. 1946--June 2026)}} \\[2.5pt]
\midrule\addlinespace[2.5pt]
Average Return & 13.01\% & 12.52\% & 12.13\% & 11.98\% & 11.92\% & 12.10\% \\
Volatility & 19.66\% & 17.98\% & 15.57\% & 14.46\% & 13.49\% & 14.19\% \\
Sharpe Ratio & 0.47 & 0.48 & 0.53 & 0.57 & 0.60 & 0.58 \\
Monthly Turnover & 7.24\% & 6.45\% & 3.93\% & 2.32\% & 1.06\% & 1.02\% \\
Target-Weight Gini & 0.90 & 0.70 & 0.43 & 0.27 & 0.13 & 0.00 \\
\midrule\addlinespace[2.5pt]
\multicolumn{7}{c}{{Example 3: Multi-asset ETFs (Aug. 2008--July 2026)}} \\[2.5pt]
\midrule\addlinespace[2.5pt]
Average Return & 6.45\% & 7.64\% & 7.26\% & 6.88\% & 5.72\% & 6.50\% \\
Volatility & 15.76\% & 12.66\% & 9.85\% & 8.53\% & 7.40\% & 9.50\% \\
Sharpe Ratio & 0.32 & 0.50 & 0.60 & 0.65 & 0.59 & 0.54 \\
Monthly Turnover & 19.70\% & 12.30\% & 7.42\% & 4.45\% & 1.44\% & 1.53\% \\
Target-Weight Gini & 0.79 & 0.58 & 0.36 & 0.25 & 0.26 & 0.00 \\
\bottomrule
\end{tabular*}

%% file: sections/conclusion.tex
\section{Conclusion} \label{sec:conclusion}

This paper proposes the Risk-Budgeted Mean-Variance (RBMV) portfolio, a framework that connects mean-variance optimization and risk budgeting. Building on the logarithmic formulation of risk budgeting of \cite{Maillard2010JPM}, we add to the risk budgeting program a minimum expected return and a maximum volatility. The resulting problem is convex and has a unique solution whenever it is feasible. It nests the risk budgeting portfolio when the moment constraints are slack, and otherwise departs from the desired risk budget only as much as needed to meet the investor's return and volatility requirements.

Our main contribution is to give the investor a single, transparent lever over the trade-off between expected returns and the distribution of risk across assets. Mean-variance and risk budgeting are usually seen as competing frameworks. The first targets the best trade-off between expected return and volatility but tends to concentrate weights and risk in a few assets and is fragile to estimation error. The second controls risk concentration but ignores expected returns. RBMV moves between the two through the return floor. The distance between the portfolio's normalized risk contributions and the budget then yields a cost curve that tells the investor how much risk budgeting must be given up for each increment of expected return. In our calibrated example, RBMV stays closer to the risk budget than a linear interpolation between the risk parity and mean-variance weights at every interior return target.

We take the methodology to three empirical settings that challenge it in different ways: large U.S. stocks, industry portfolios, and multi-asset ETFs. In all three, the RBMV portfolios earn higher average returns than Risk Parity while trading much less, holding much less concentrated portfolios, and suffering smaller drawdowns than MV. This return advantage survives realistic transaction costs. The distance to the risk budget is ordered by the return requirement at every formation date, and the results are robust to shrinkage estimators of the covariance matrix. The gains are largest where estimation error makes mean-variance portfolios fragile or where risk parity leaves returns on the table, and smallest where mean-variance optimization plays at home.

Several avenues remain open. First, while we measure risk by volatility, the construction extends to other risk measures that are homogeneous of degree one, such as expected shortfall. For these measures risk contributions may lack closed forms, and stochastic optimization methods such as that of \cite{daCosta2023risk} become relevant. Second, we fix the return requirement $\alpha$ and use equal risk budgets. Choosing $\alpha$ adaptively over time, or budgeting risk across asset classes or risk factors as in \cite{Roncalli2016QF} and \cite{Lassance2022OR}, are natural extensions. Finally, transaction costs enter our analysis only ex post. Incorporating them into the optimization, or embedding RBMV in a multi-period setting as in \cite{li2022multi} and \cite{pesenti2024risk}, would make the framework closer to how portfolios are managed in practice.

%% file: sections/appendix.tex
\section{Proofs} \label{app:proofs}

\begin{proof}[Proof of Lemma~\ref{prop:RB-equivalent}]
If $\vv$ satisfies \eqref{eq:RB_def}, then the cross-conditions in \eqref{eq:RB-cross-condition} follow immediately. Conversely, summing \eqref{eq:RB-cross-condition} over $j$ and using $\sum_{j=1}^d b_j=1$ and Euler's identity \eqref{eq:sigma_equals_RC} yields
\[
b_i\sigma(R(\vv)) = b_i\sum_{j=1}^d\RC_j(\vv)
= \RC_i(\vv)\sum_{j=1}^d b_j = \RC_i(\vv).
\]
Together with the full-investment condition \eqref{eq:RB-total-condition}, this is precisely the risk budgeting definition.
\end{proof}

\begin{proof}[Proof of Proposition~\ref{prop:RB-opim-old}]
We define the Lagrangian function
\begin{equation}
\label{eq:opt_RB}
J(\vv, \lambda)\equiv \sigma(R(\vv)) - \lambda \sum_{i = 1}^d b_i \log(v_i)
\, ,
\end{equation}
where the parameter $\lambda \ge 0$ corresponds to the Lagrange multiplier. Taking derivatives with respect to $v_i$, $i = 1, \ldots, d$, we obtain
\begin{align}
\partial_{v_i} J(\vvstar, \lambda) = \frac{\partial \sigma(R(\vv^*))}{\partial v_i} - \lambda \frac{b_i}{\vstar_i}\, .
\end{align}
Imposing the first order condition yields, for all $i = 1, \ldots, d$,
\begin{align}
\label{eq:lambda}
\lambda = \frac{\vstar_i}{b_i}\cdot \frac{\partial \sigma(R(\vv^*))}{\partial v_i}
= \frac{1}{b_i} \RC_i(\vvstar), \qquad \text{for all} \quad i =1, \ldots, d \, .
\end{align}

Hence, the optimal $\vvstar$ fulfills \eqref{eq:RB-cross-condition}. By homogeneity, we may define $\vv \equiv C\vvstar$ so that the exposure $\vv$ also satisfies $v_0 = \sum_{i=1}^{d}v_i$. By Lemma~\ref{prop:RB-equivalent}, this yields the desired risk budgeting portfolio.

Conversely, if we are given strictly positive exposures $v_i$ such that the conditions in \eqref{eq:RB-cross-condition} hold, then all ratios $\frac{\RC_i(\vv)}{b_i}$ are equal.
We can scale the $v_i$'s using a positive factor $C$ such that $x_i \equiv C v_i$ and $\sum_{i=1}^d b_i \log(x_i) = 0$, yielding a vector $\boldsymbol{x}$ at the boundary of the feasible region. By homogeneity of the risk contribution, all ratios $\frac{\RC_i(\boldsymbol{x})}{b_i}$ remain equal (scaled by $C$). Their common value is positive because their $b_i$-weighted sum is $\sigma(R(\boldsymbol{x}))>0$, so we can define a positive $\lambda$ via Equation~\eqref{eq:lambda}. Given such $\lambda$, $\boldsymbol{x}$ is feasible and satisfies stationarity and complementary slackness. Since the optimization problem is convex and has a strictly feasible point, these conditions are necessary and sufficient for optimality, implying that $\boldsymbol{x}$ is a solution of \eqref{eqn:RB-optimisation1}.
\end{proof}

\clearpage
\section{Tables} \label{app:tables}

\begin{table}[htbp]
  \centering
  \footnotesize
  \caption{Full-sample average managed-portfolio performance using linear shrinkage. Average Return, Volatility, and Sharpe Ratio are annualized. Monthly Turnover is average monthly one-way turnover (half-L1); Target-Weight Gini is averaged across implemented allocations.}
  \label{tab:performance-linear-preview}
  \input{tables/tab_performance_linear.tex}
\end{table}

\clearpage

\begin{table}[htbp]
  \centering
  \footnotesize
  \caption{Full-sample average managed-portfolio performance using nonlinear shrinkage. Average Return, Volatility, and Sharpe Ratio are annualized. Monthly Turnover is average monthly one-way turnover (half-L1); Target-Weight Gini is averaged across implemented allocations.}
  \label{tab:performance-nl-preview}
  \input{tables/tab_performance_nl.tex}
\end{table}

\clearpage
\section{Figures} \label{app:figures}

\begin{figure}[htbp]
  \centering
  \caption{Break-even proportional transaction costs relative to Risk Parity using linear and nonlinear shrinkage. For each example and strategy, the bar is the constant cost per dollar traded, charged on purchases and sales, at which the strategy's arithmetic average monthly return equals that of Risk Parity using the same estimator after accounting for both portfolios' turnover. Costs are reported in basis points, and the panels share a common scale.}
  \label{fig:break-even-shrinkage-preview}
  \includegraphics[width=\textwidth]{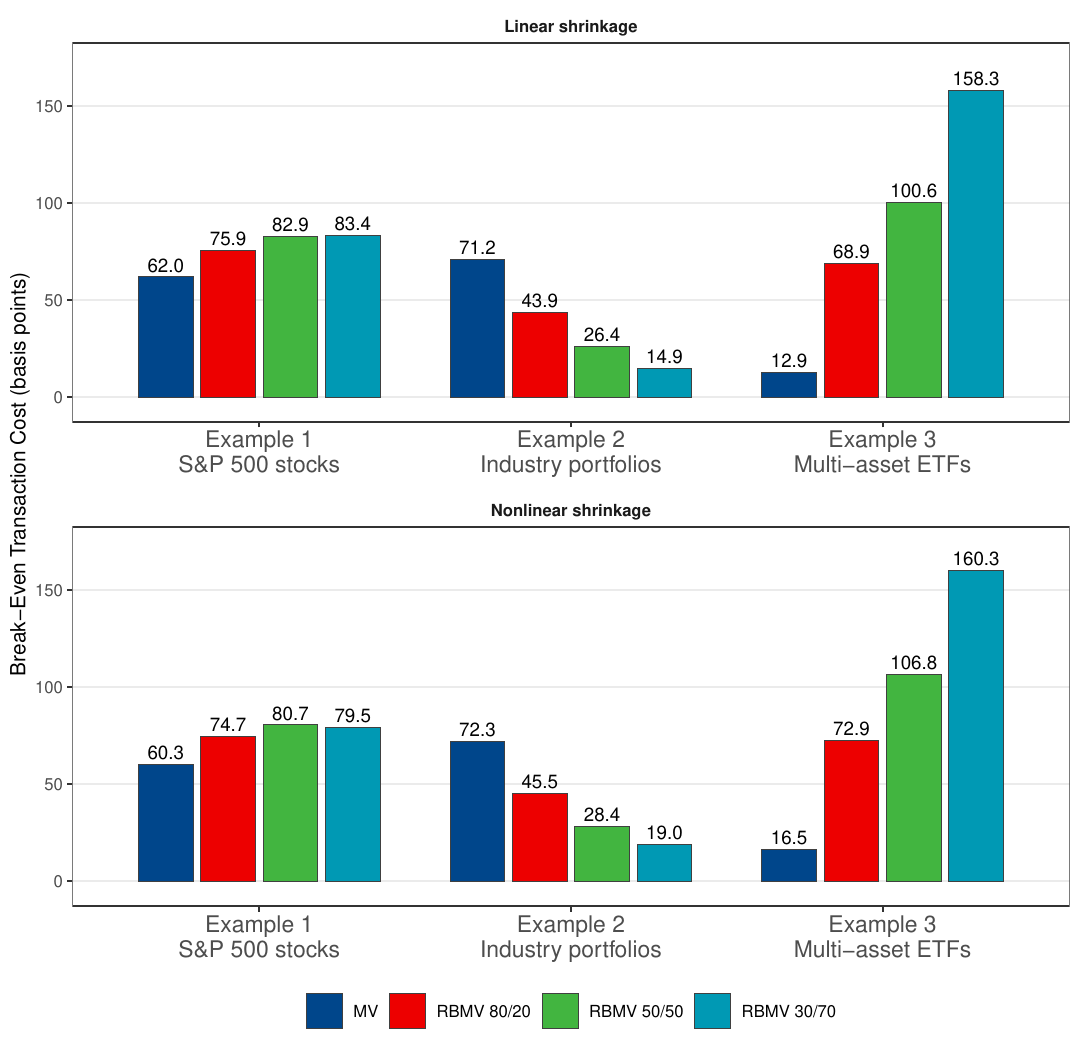}
\end{figure}

\begin{figure}[p]
  \centering
  \caption{Managed-portfolio NAV using linear shrinkage. NAV is plotted on a logarithmic scale, and grey bands mark NBER recessions. Each panel uses independent axes.}
  \label{fig:nav-linear-preview}
  \includegraphics[width=\textwidth]{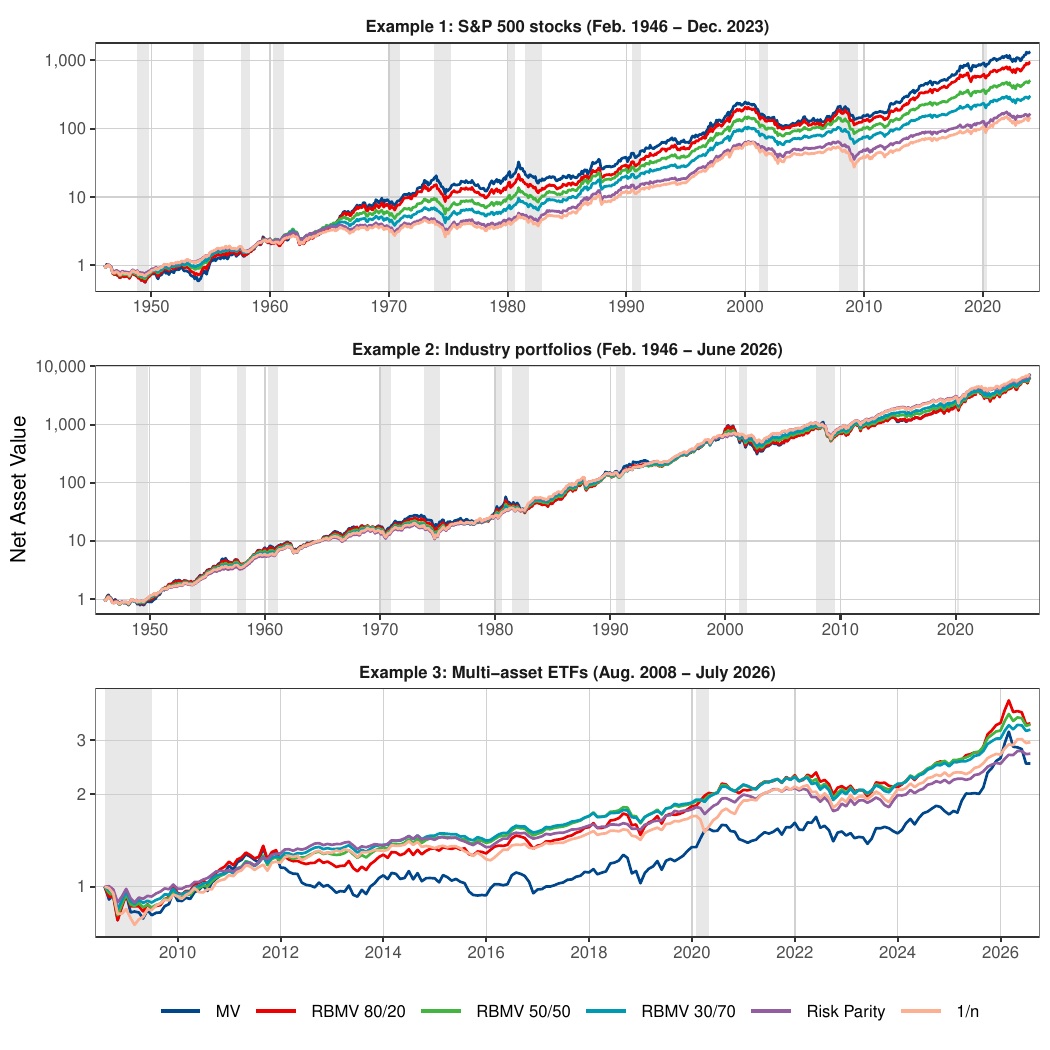}
\end{figure}

\begin{figure}[p]
  \centering
  \caption{Managed-portfolio drawdowns using linear shrinkage. Drawdown is computed from published ending NAV relative to its running maximum, and grey bands mark NBER recessions. Each panel uses independent axes.}
  \label{fig:drawdown-linear-preview}
  \includegraphics[width=\textwidth]{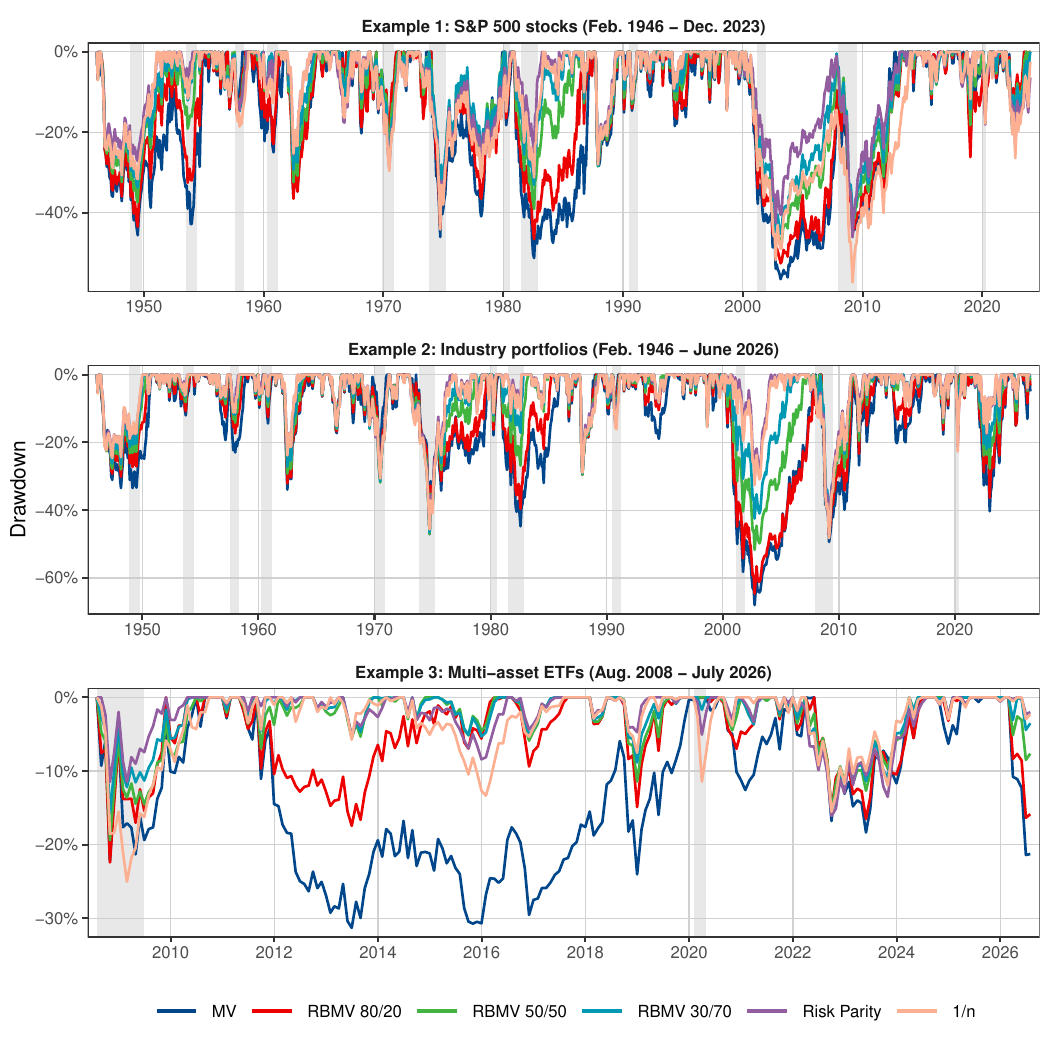}
\end{figure}

\begin{figure}[p]
  \centering
  \caption{Cumulative 36-month managed-portfolio returns using linear shrinkage. Each observation covers 36 consecutive realized months, and grey bands mark NBER recessions. Each panel uses independent axes.}
  \label{fig:rolling36-linear-preview}
  \includegraphics[width=\textwidth]{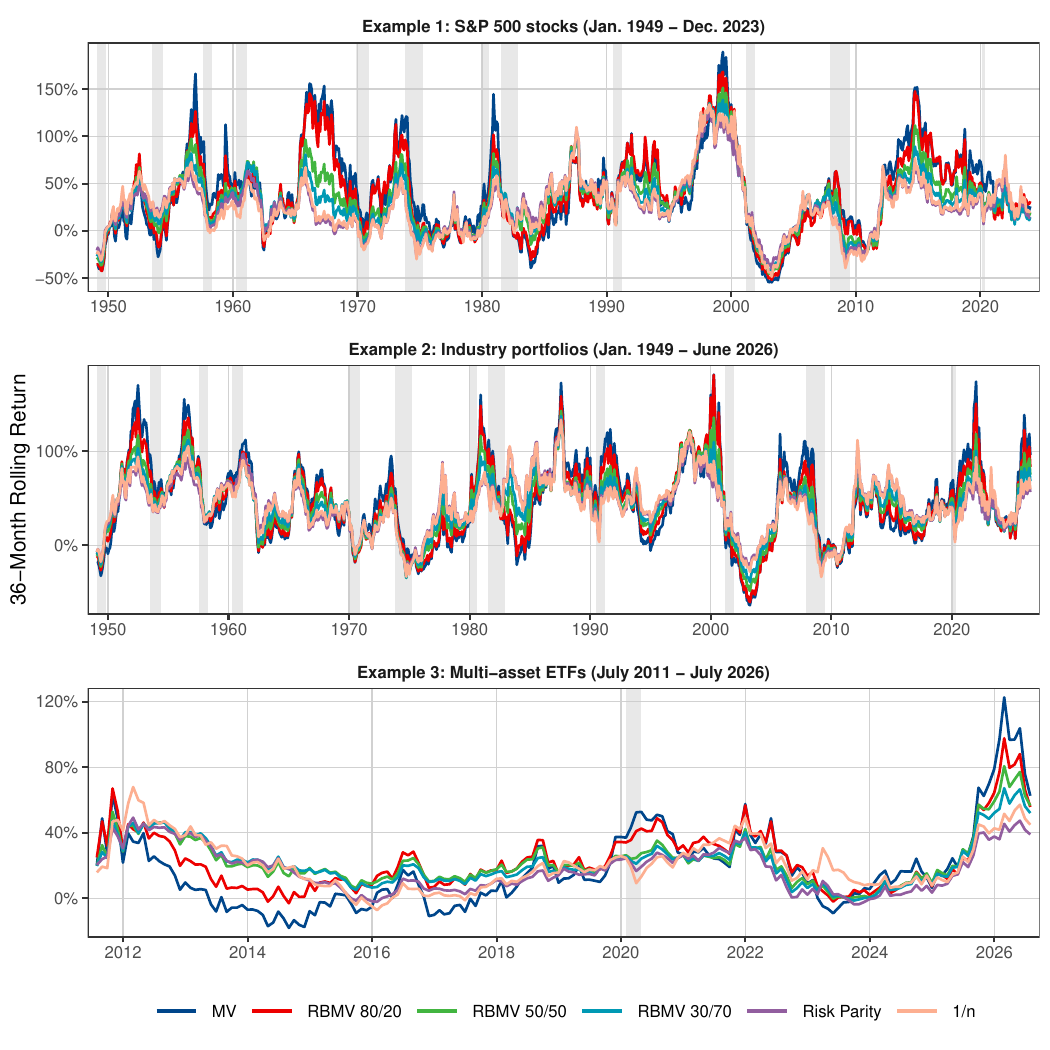}
\end{figure}

\begin{figure}[p]
  \centering
  \caption{Trailing six-calendar-month average L2 distance from the equal-risk budget using linear shrinkage. Distances use saved estimated risk shares at formation, including the terminal target; the initial incomplete windows are not plotted. The $1/n$ diagnostic uses linear shrinkage, grey bands mark NBER recessions, and panels share the same y limits with independent date axes. Panel periods cover all saved formation dates.}
  \label{fig:risk-distance-linear-preview}
  \includegraphics[width=\textwidth]{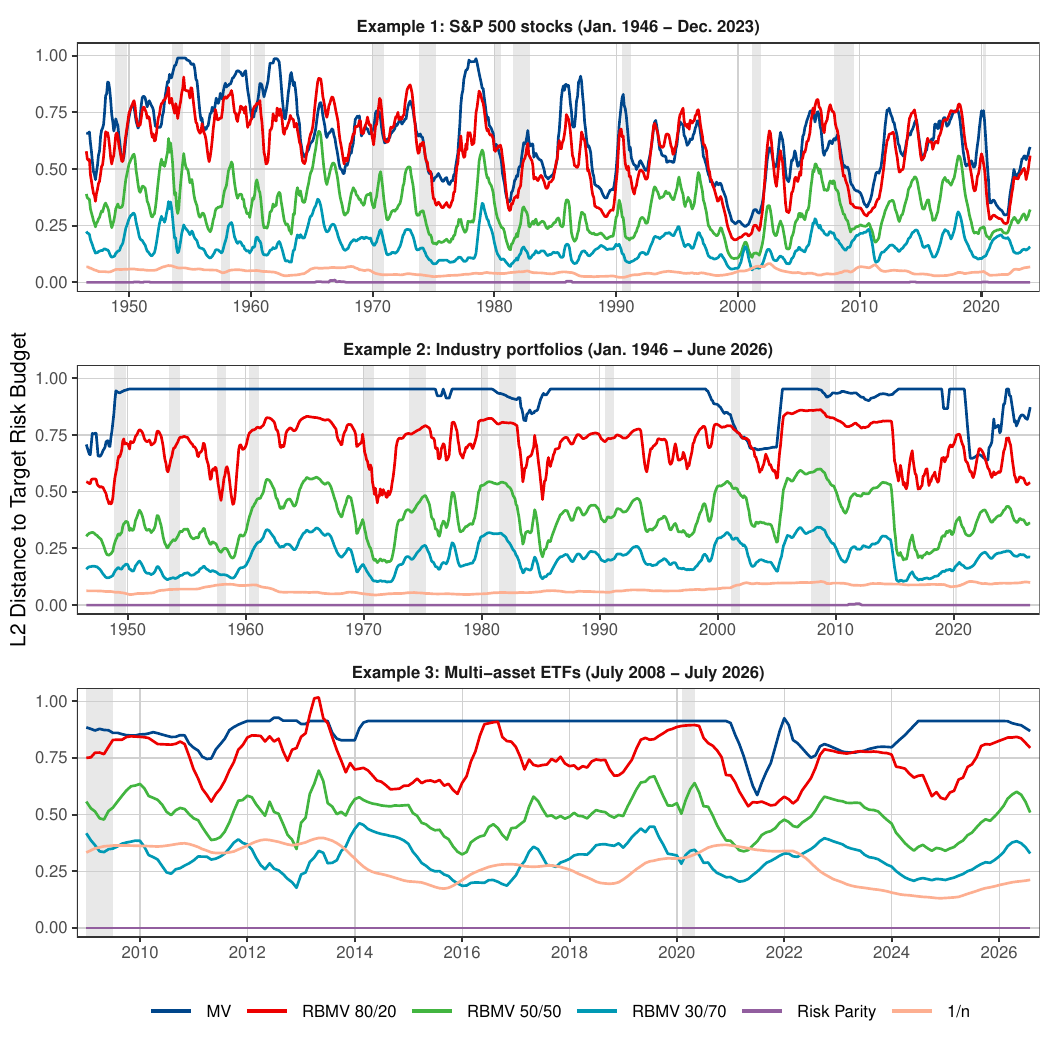}
\end{figure}

\begin{figure}[p]
  \centering
  \caption{Managed-portfolio NAV using nonlinear shrinkage. NAV is plotted on a logarithmic scale, and grey bands mark NBER recessions. Each panel uses independent axes.}
  \label{fig:nav-nl-preview}
  \includegraphics[width=\textwidth]{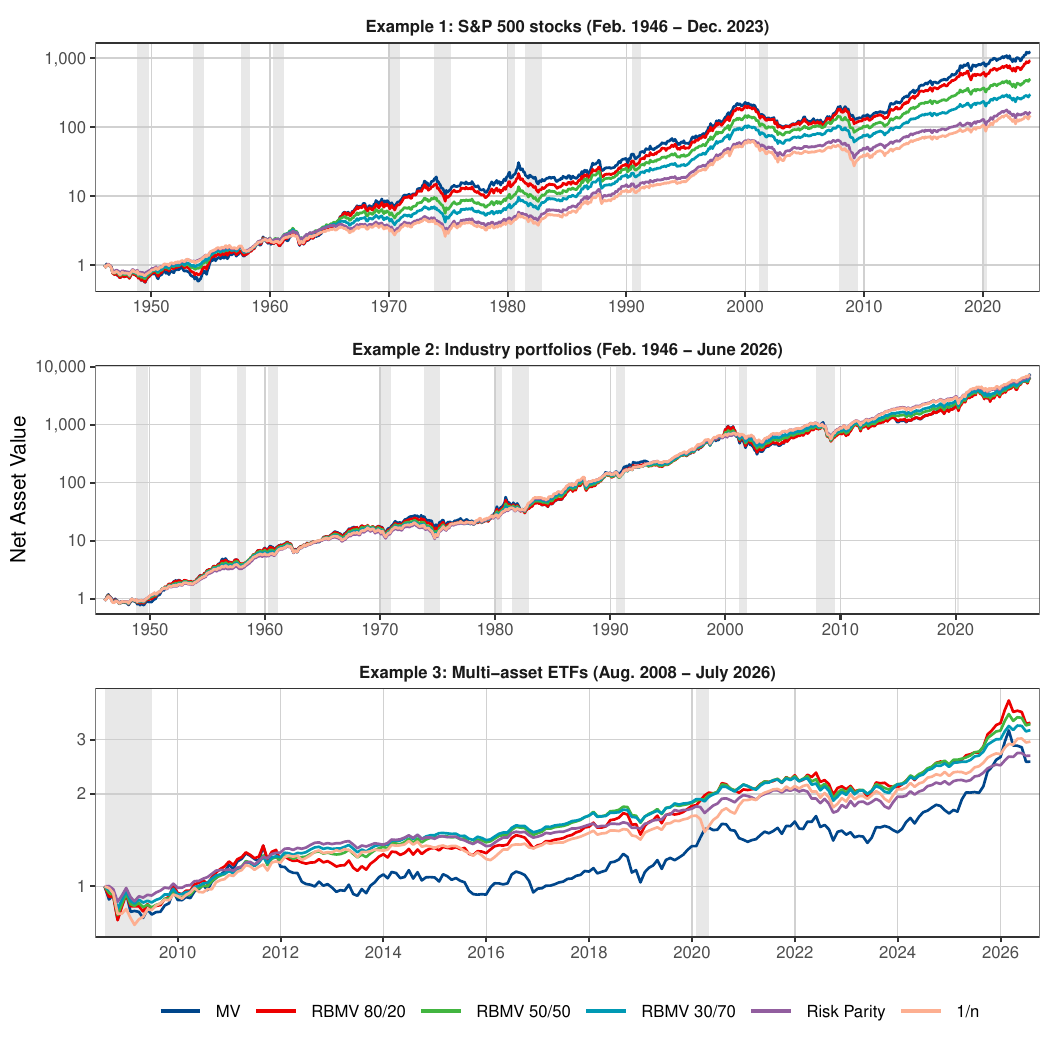}
\end{figure}

\begin{figure}[p]
  \centering
  \caption{Managed-portfolio drawdowns using nonlinear shrinkage. Drawdown is computed from published ending NAV relative to its running maximum, and grey bands mark NBER recessions. Each panel uses independent axes.}
  \label{fig:drawdown-nl-preview}
  \includegraphics[width=\textwidth]{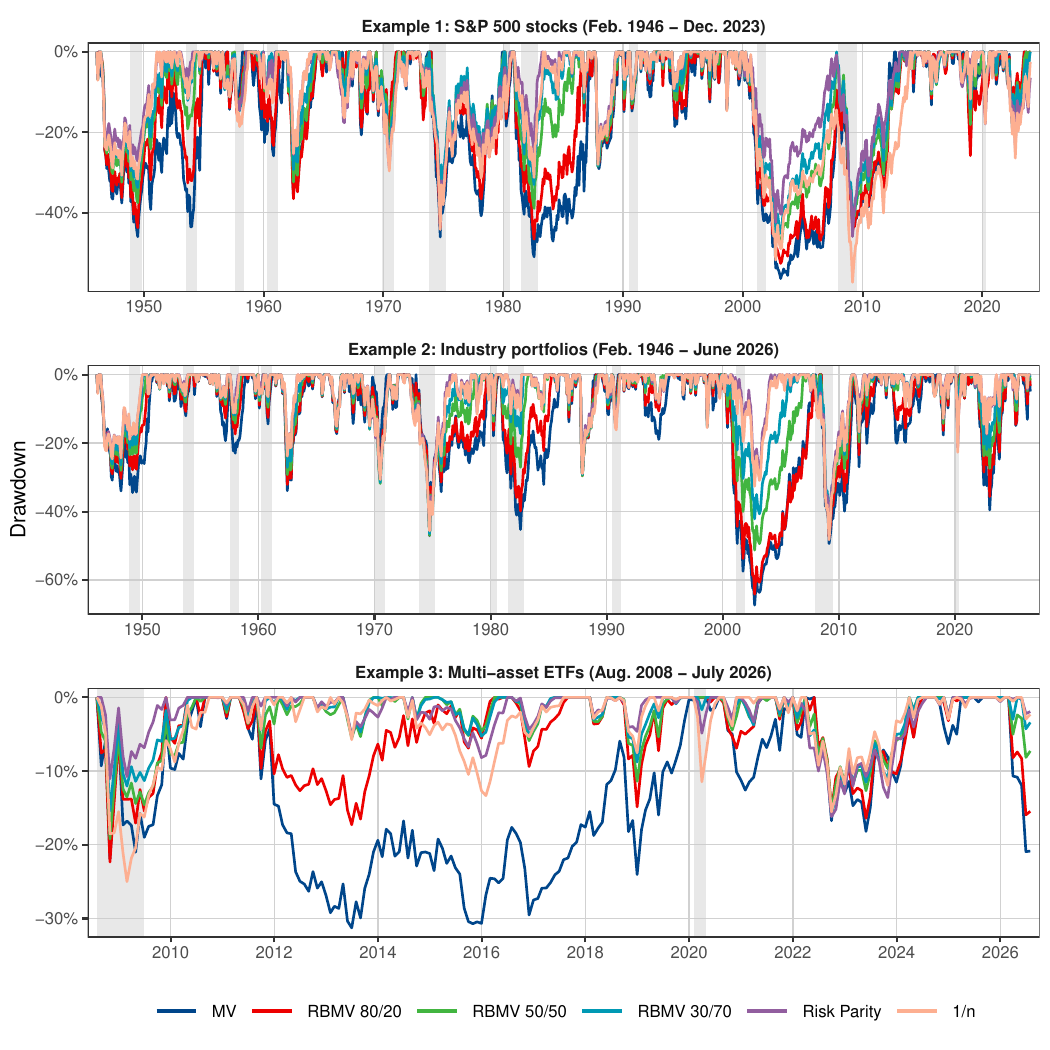}
\end{figure}

\begin{figure}[p]
  \centering
  \caption{Cumulative 36-month managed-portfolio returns using nonlinear shrinkage. Each observation covers 36 consecutive realized months, and grey bands mark NBER recessions. Each panel uses independent axes.}
  \label{fig:rolling36-nl-preview}
  \includegraphics[width=\textwidth]{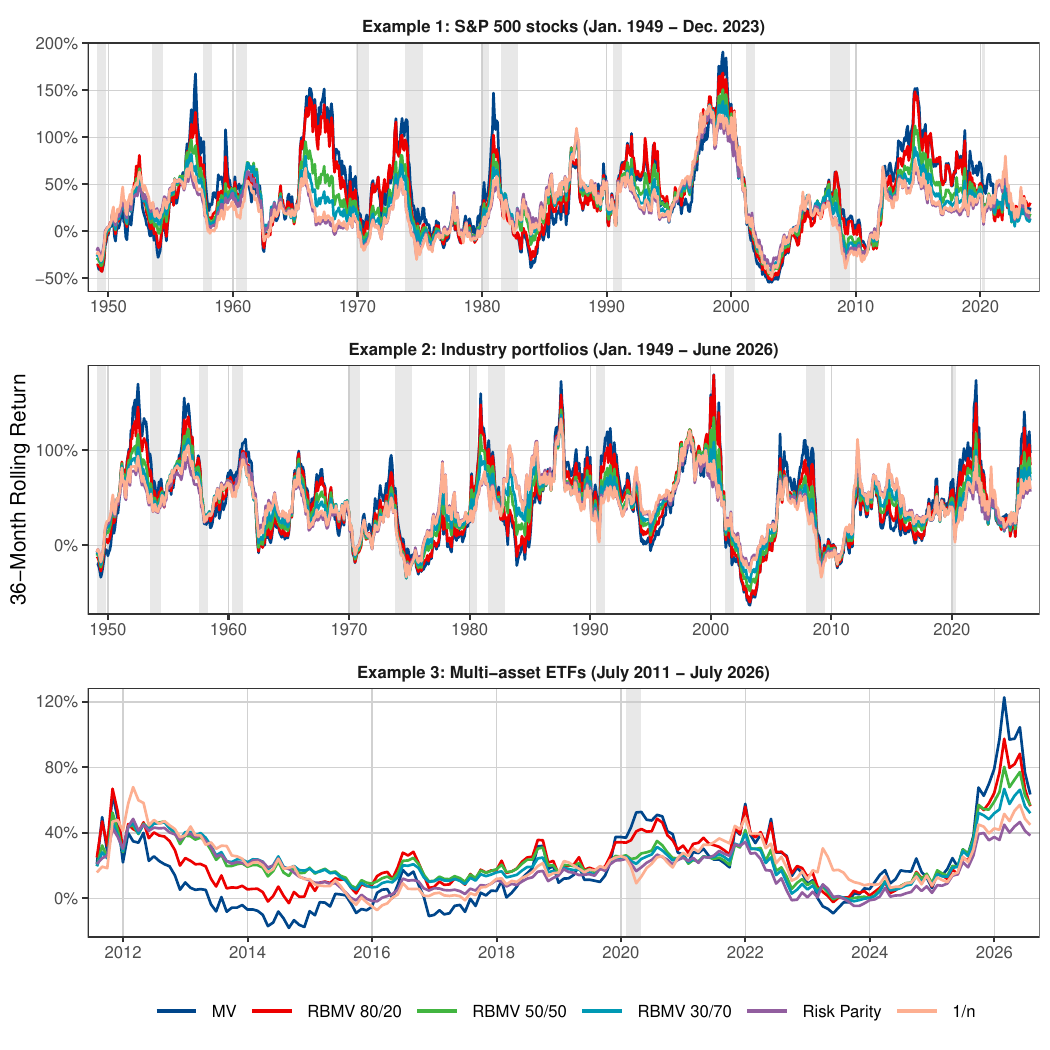}
\end{figure}

\begin{figure}[p]
  \centering
  \caption{Trailing six-calendar-month average L2 distance from the equal-risk budget using nonlinear shrinkage. Distances use saved estimated risk shares at formation, including the terminal target; the initial incomplete windows are not plotted. The $1/n$ diagnostic uses nonlinear shrinkage, grey bands mark NBER recessions, and panels share the same y limits with independent date axes. Panel periods cover all saved formation dates.}
  \label{fig:risk-distance-nl-preview}
  \includegraphics[width=\textwidth]{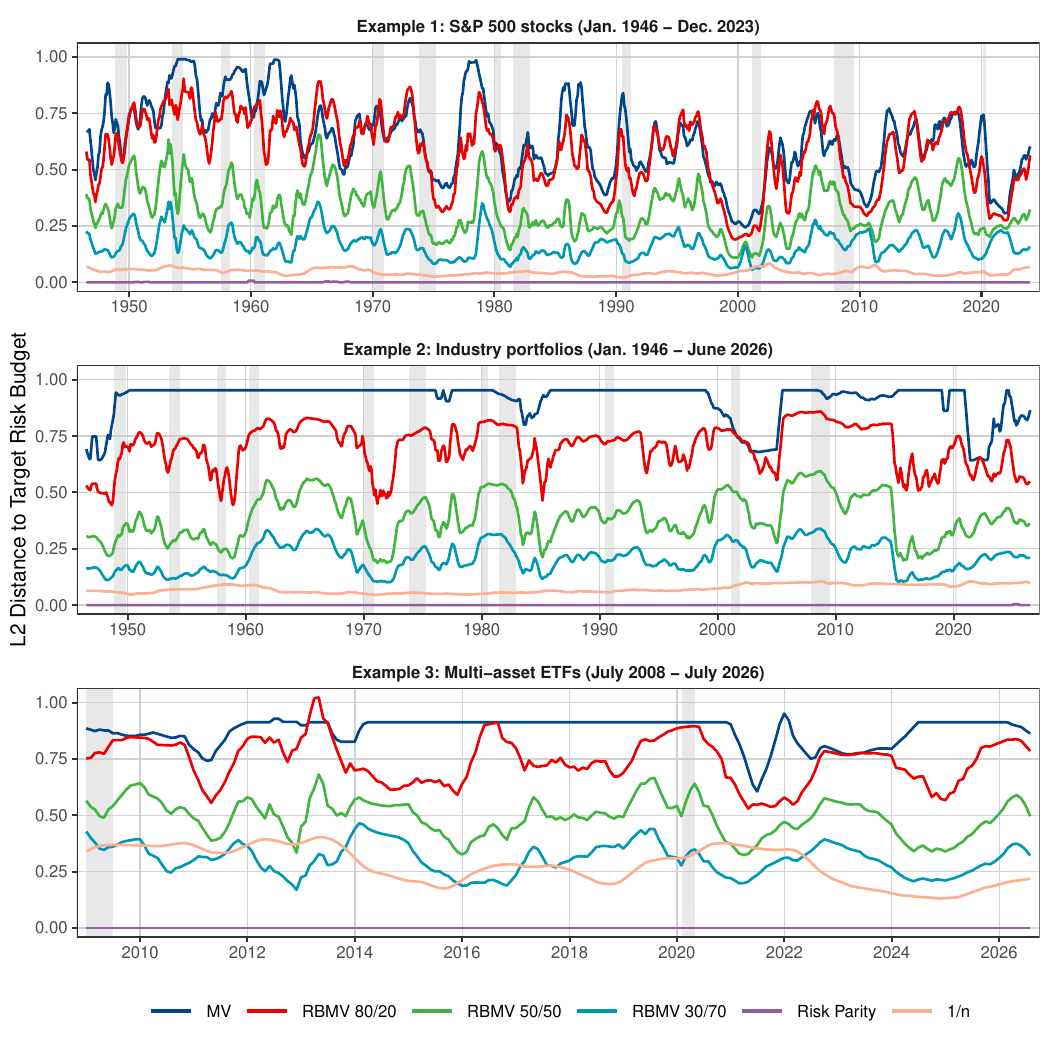}
\end{figure}

%% file: tables/tab_performance_linear.tex
\begin{tabular*}{\linewidth}{@{\extracolsep{\fill}}lcccccc}
\toprule
Statistic & MV & RBMV 80/20 & RBMV 50/50 & RBMV 30/70 & Risk Parity & 1/n \\
\midrule\addlinespace[2.5pt]
\multicolumn{7}{c}{{Example 1: S\&P 500 stocks (Feb. 1946--Dec. 2023)}} \\[2.5pt]
\midrule\addlinespace[2.5pt]
Average Return & 11.21\% & 10.50\% & 9.23\% & 8.38\% & 7.50\% & 7.49\% \\
Volatility & 19.70\% & 18.33\% & 15.49\% & 14.29\% & 13.53\% & 14.54\% \\
Sharpe Ratio & 0.38 & 0.37 & 0.36 & 0.33 & 0.28 & 0.26 \\
Monthly Turnover & 30.45\% & 22.02\% & 14.21\% & 9.90\% & 5.50\% & 5.10\% \\
Target-Weight Gini & 0.93 & 0.68 & 0.47 & 0.33 & 0.17 & 0.00 \\
\midrule\addlinespace[2.5pt]
\multicolumn{7}{c}{{Example 2: Industry portfolios (Feb. 1946--June 2026)}} \\[2.5pt]
\midrule\addlinespace[2.5pt]
Average Return & 12.98\% & 12.50\% & 12.11\% & 11.97\% & 11.93\% & 12.10\% \\
Volatility & 19.77\% & 18.07\% & 15.60\% & 14.48\% & 13.50\% & 14.19\% \\
Sharpe Ratio & 0.46 & 0.48 & 0.53 & 0.56 & 0.60 & 0.58 \\
Monthly Turnover & 7.24\% & 6.48\% & 3.93\% & 2.32\% & 1.06\% & 1.02\% \\
Target-Weight Gini & 0.90 & 0.70 & 0.44 & 0.27 & 0.13 & 0.00 \\
\midrule\addlinespace[2.5pt]
\multicolumn{7}{c}{{Example 3: Multi-asset ETFs (Aug. 2008--July 2026)}} \\[2.5pt]
\midrule\addlinespace[2.5pt]
Average Return & 6.41\% & 7.64\% & 7.27\% & 6.94\% & 5.84\% & 6.50\% \\
Volatility & 15.78\% & 12.67\% & 9.88\% & 8.60\% & 7.55\% & 9.50\% \\
Sharpe Ratio & 0.32 & 0.50 & 0.60 & 0.65 & 0.59 & 0.54 \\
Monthly Turnover & 19.63\% & 12.29\% & 7.37\% & 4.32\% & 1.44\% & 1.53\% \\
Target-Weight Gini & 0.79 & 0.59 & 0.36 & 0.25 & 0.24 & 0.00 \\
\bottomrule
\end{tabular*}

%% file: tables/tab_performance_nl.tex
\begin{tabular*}{\linewidth}{@{\extracolsep{\fill}}lcccccc}
\toprule
Statistic & MV & RBMV 80/20 & RBMV 50/50 & RBMV 30/70 & Risk Parity & 1/n \\
\midrule\addlinespace[2.5pt]
\multicolumn{7}{c}{{Example 1: S\&P 500 stocks (Feb. 1946--Dec. 2023)}} \\[2.5pt]
\midrule\addlinespace[2.5pt]
Average Return & 11.12\% & 10.47\% & 9.20\% & 8.35\% & 7.50\% & 7.49\% \\
Volatility & 19.78\% & 18.36\% & 15.49\% & 14.27\% & 13.52\% & 14.54\% \\
Sharpe Ratio & 0.37 & 0.37 & 0.35 & 0.33 & 0.28 & 0.26 \\
Monthly Turnover & 30.51\% & 22.10\% & 14.28\% & 9.97\% & 5.50\% & 5.10\% \\
Target-Weight Gini & 0.93 & 0.68 & 0.47 & 0.34 & 0.17 & 0.00 \\
\midrule\addlinespace[2.5pt]
\multicolumn{7}{c}{{Example 2: Industry portfolios (Feb. 1946--June 2026)}} \\[2.5pt]
\midrule\addlinespace[2.5pt]
Average Return & 12.99\% & 12.51\% & 12.12\% & 11.98\% & 11.92\% & 12.10\% \\
Volatility & 19.70\% & 18.01\% & 15.58\% & 14.46\% & 13.49\% & 14.19\% \\
Sharpe Ratio & 0.47 & 0.48 & 0.53 & 0.56 & 0.60 & 0.58 \\
Monthly Turnover & 7.21\% & 6.43\% & 3.93\% & 2.32\% & 1.07\% & 1.02\% \\
Target-Weight Gini & 0.90 & 0.70 & 0.44 & 0.27 & 0.13 & 0.00 \\
\midrule\addlinespace[2.5pt]
\multicolumn{7}{c}{{Example 3: Multi-asset ETFs (Aug. 2008--July 2026)}} \\[2.5pt]
\midrule\addlinespace[2.5pt]
Average Return & 6.46\% & 7.63\% & 7.26\% & 6.89\% & 5.73\% & 6.50\% \\
Volatility & 15.75\% & 12.65\% & 9.85\% & 8.53\% & 7.41\% & 9.50\% \\
Sharpe Ratio & 0.32 & 0.50 & 0.60 & 0.65 & 0.59 & 0.54 \\
Monthly Turnover & 19.69\% & 12.30\% & 7.41\% & 4.44\% & 1.44\% & 1.53\% \\
Target-Weight Gini & 0.79 & 0.58 & 0.36 & 0.25 & 0.26 & 0.00 \\
\bottomrule
\end{tabular*}